\documentclass[aps,prx,twocolumn,superscriptaddress,floatfix]{revtex4-2}
\usepackage{amsfonts}
\usepackage{amssymb,amstext,amsmath}
\usepackage{graphicx}
\usepackage{bm}
\usepackage{color}
\usepackage{latexsym}
\usepackage{mathtools}
\usepackage[colorlinks=true, allcolors=blue]{hyperref}
\usepackage{braket}

\begin{document}
\title{Stable long-range multipartite entanglement from a single local pump}
\author{Revathy B. S}
\affiliation{Raman Research Institute, Bangalore 560080, India}
\author{Nigel R. Cooper}
\affiliation{\makebox[\linewidth][c]{T.C.M. Group, Cavendish Laboratory, University of Cambridge, JJ Thomson Avenue, Cambridge CB3 0HE, United Kingdom}}
\author{Shovan Dutta}
\affiliation{Raman Research Institute, Bangalore 560080, India}
\affiliation{Max-Planck-Institut f\"ur Physik Komplexer Systeme, 01187 Dresden, Germany}

%\date{\today}

\begin{abstract}
We show how one can harness a symmetric star-shaped network of qubits with a single incoherent pump at the center to autonomously prepare and stabilize a broad class of long-range multipartite entangled states. This includes rainbow states of Bell pairs, W states, as well as a family of matrix product states with tunable bond dimension, nonlocal string order, and symmetry-protected topology such as the AKLT state. The construction works for any number of legs of the star and sites per leg. The core mechanism uses free-fermion dynamics to encode quantum information nonlocally into a decoherence-free subspace, which survives certain types of fermion interactions. We show how the star geometry allows one to locally simulate this fermionic physics with the help of one or few ancilla qubits that mediate the interactions at the center of the star. By varying the initial state of the ancillas and the number of legs, one can control the steady state. We also discuss a protocol to realize the ancilla-mediated coupling by modulating pairwise interactions, allowing one to prepare the steady states on experimentally accessible timescales.
\end{abstract}

\maketitle
%%%%%%%%%%%%%%%%%%%%%%%%%%%%%%%%%%%%%%%%%%%%%%%%%%%%%%%%%%%%%%%%%%%%%

\section{Introduction}
 
Entanglement has emerged as a key resource in quantum information processing and other quantum technologies \cite{RevModPhys.81.865}. While bipartite entanglement, exemplified by Bell pairs, has been widely explored, multipartite entangled states possess richer structure and offer distinct advantages for specific quantum information tasks including metrology and sensing \cite{PhysRevLett.96.010401, RevModPhys.89.035002}, secret sharing \cite{PhysRevA.59.1829}, and error correction \cite{PRXQuantum.6.020331}. Thus, considerable effort has gone into understanding, classifying, and harnessing different types of multipartite entangled states \cite{PhysRevLett.87.040401, Greenberger1989}. For example, $W$ and Dicke states are robust to particle loss and can be used for quantum teleportation and communication \cite{Park2025}, whereas GHZ states exhibit increased sensitivity, making it of utmost importance to quantum sensing and metrology \cite{PhysRevResearch.5.023124}. Such applications, however, necessitate the generation and stabilization of entanglement shared among multiple distant qubits in dissipative environments. This fundamental and technological challenge has fueled rapid advances in a variety of experimental platforms such as superconducting circuits \cite{PhysRevX.10.021054, DiCarlo2010, PhysRevLett.122.110501}, photonic systems \cite{Thomas2022}, trapped ions \cite{PhysRevLett.74.4091, Sackett2000, Leibfried2005}, cold atoms and Rydberg atoms \cite{Omran2019, PhysRevA.104.012618}, which have enabled unprecedented levels of control over quantum states, opening new avenues for the generation of structured entangled states.

A general approach to prepare entangled states uses quantum circuits composed of local unitary gates and measurements. However, generating long-range entanglement through local unitary operations requires circuit depths that scale with system size. This poses significant experimental challenges owing to the accumulation of errors and decoherence with the number of sequential operations, limiting the scalability of such protocols. Alternative protocols based on local operations and classical communications, finite-depth unitary circuits, and weak measurements have been proposed to mitigate some of these challenges \cite{PhysRevLett.134.170601, PhysRevLett.131.200201, PhysRevLett.127.220503}.

A distinct and more targeted approach is to simulate continuous-time dynamics of free fermions using static coupling among qubits, which can give rise to Bell pairs \cite{Alkurtass2014, Christandl2017, Pitsios2017, Dutta2024, Wang2026}, $W$ states \cite{Bru2005, Kay2017, romeiro2026scalable}, and more generally fermionic gaussian states \cite{langer2026matchgate}. However, such states arise at specific times during unitary time evolution or as ground states of strongly inhomogeneous models \cite{Vitagliano2010, Ramirez2014, SamosSenzdeBuruaga2026}, which are hard to realize. Additionally, encoding fermions with locally interacting qubits is generally limited to one dimension. In higher dimensions, maintaining the anticommutation of fermions requires nonlocal parity strings acting on the qubits \cite{Chien2026}. Consequently, a local fermion hopping corresponds to a nonlocal spin interaction, which makes a qubit-based realization considerably more challenging, requiring sophisticated encodings \cite{Bravyi2002, Verstraete2005}.

A more universal problem is that multipartite entanglement is fragile and difficult to stabilize in the presence of dissipation. Interactions with external degrees of freedom generally induce decoherence and degrade the entanglement. Nonetheless, recent theoretical and experimental advances enabling precise control over the environment have shown that suitably engineered dissipation can also drive and stabilize desired entangled states \cite{Poyatos1996, Kraus2008, Verstraete2009, Harrington2022}. This approach has been used to realize multipartite entangled states of up to five qubits \cite{Barreiro2011, Lin2013, Shankar2013, Chen2025, Li2025, Guo2026}. However, high-fidelity stabilization of useful many-body entangled states remains elusive. Part of the challenge arises from the requirement of complex, nonlocal dissipation to stabilize entangled states as dark states \cite{Kraus2008}. Recent theoretical studies have pointed out that, instead, combining simple dissipation with Hamiltonian engineering may provide a more versatile and experimentally feasible route for many-body state preparation \cite{Reiter2016, Chu2026, Alba2026}.

\begin{figure}[t]
\includegraphics[width=\columnwidth]{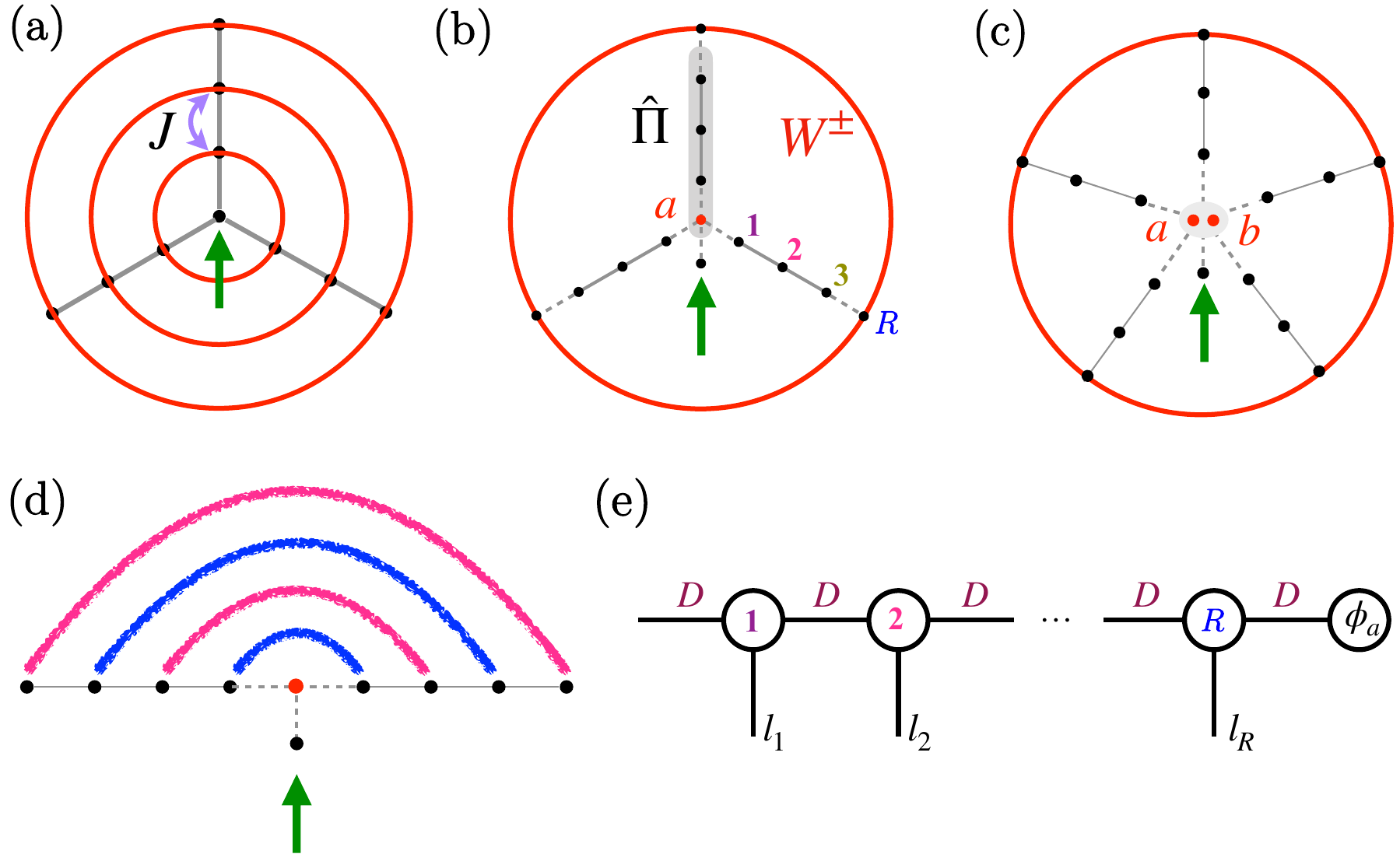}
\caption{(a) Free fermion hopping on a star shaped network with a central incoherent pump produces a $W$ state on each ring. (b) For the equivalent qubit model, the central coupling is mediated by an ancilla qubit, and a leg parity measurement $\hat{\Pi}$ projects the last ring onto one of two $W$ states. (c) $N$ legs require $\lfloor N/2 \rfloor$ ancillas. (d) For $N=2$, the steady state is a rainbow of Bell pairs or a superposition of two such rainbow states. (e) Generally, the steady state is an SO($N$)-symmetric MPS of uniform bond dimension $D$ and SPT order.}
\label{Fig1}
\end{figure}

In this work, we show that one can employ a simple star-shaped connectivity among qubits to generate stable long-range multipartite entanglement, using only static nearest-neighbor exchange coupling and a single onsite dissipative drive (Fig.~\ref{Fig1}). The star topology allows one to encode local fermions by mediating the coupling between the central spin and its neighbors through one or few ancilla spins \cite{Cramp2013, Backens2019}. The incoherent pump or resetting at the center populates the rotationally symmetric fermion modes, producing a series of fermionic $W$ states at increasing distances. In terms of the qubits, this simple mechanism leads to a wide class of highly structured bipartite and multipartite states governed on the number of legs, including rainbow states of Bell pairs, $W$ states, and a hierarchy of matrix product states (MPS) with variable bond dimension, nonlocal string order, and symmetry-protected topology (SPT). Moreover, the initial state of the ancilla acts as control, allowing one to steer the evolution to a desired subspace of steady states. The approach works for any number of legs of the star and any number of sites per leg. It also persists in the presence of fermion interactions provided they preserve the total population of the symmetric modes.

For a two-leg star, the steady state is a rainbow of Bell pairs formed between mirror conjugate sites [Fig.~\ref{Fig1}(d)]. By varying the initial state of the ancilla, one can also produce an equal, macroscopic superposition of two orthogonal rainbow states, or equivalently, a GHZ state of Bell pairs. Rainbow states have attracted considerable recent interest owing to their maximal long-range entanglement and volume-law entanglement entropy, and arise as ground states of strongly inhomogeneous spin chains \cite{Vitagliano2010, Ramirez2014, Ramirez2015, deBuruaga2019, PhysRevB.101.205121} and as quantum many-body scars \cite{PhysRevB.105.L060301}. Existing protocols for preparing rainbow states rely either on perfect state transfer with fine-tuned couplings \cite{Alkurtass2014, Pitsios2017}, correlated two-site dissipation \cite{Pocklington2022}, or optimally timed pulses \cite{Dutta2024}. By contrast, in our time-independent setup, a single incoherent pump drives the qubits to a rainbow steady state and the coupling along the legs can be arbitrary as long as the two legs are symmetric.

More generally, for $N$ legs our setup stabilizes SO($N$)-symmetric MPSs with site-independent tensors proportional to Clifford gamma matrices \cite{Tu2008}. For odd $N$, they realize Haldane-type symmetry-protected topology, coinciding with the celebrated Affleck-Kennedy-Lieb-Tasaki (AKLT) state \cite{AKLT1987} for $N=3$. These are known resources for measurement-based quantum computation \cite{Tu2008-iop, Wang2017, Brennen2008, Miyake2010, Kaltenbaek2010, Smith2023}. Crucially, our dissipative dynamics not only provides a way to prepare these states, but also coherently encodes $\lfloor N/2 \rfloor$ logical qubits into symmetry-protected, nonlocal degrees of freedom that form a decoherence-free subspace. Moreover, the transparent MPS structure enables heralded generation of other multipartite states. In particular, one can project the outermost qubits to a family of $W$ states by $\lfloor N/2 \rfloor$ leg-parity measurements.

Perhaps the most experimentally challenging part of our setup is the ancilla-mediated coupling, which requires interactions among three or more qubits. We show how this can be realized effectively by modulating a set of pairwise coupling among the central qubits for $N=2,3$. For high-frequency modulation, the dynamics over each period corresponds to the desired Hamiltonian. Such Floquet engineering has emerged as a powerful tool for tailoring effective quantum dynamics \cite{PhysRevX.4.031027}, and has also been proposed to realize multi-spin interactions \cite{Lee2016, Liu2020, PhysRevLett.126.250504}. We demonstrate that, in our case, the Floquet dynamics along with periodic resetting of the central qubit drives the system toward the target steady states within experimentally relevant timescales, thus providing an accessible route to stabilize these entangled states.

\section{Fermion star: $W$ rainbow}

The core mechanism can be understood by considering free fermions hopping on a star-shaped network with incoherent fermion injection at the center. In the simplest scenario, such a setup consists of $N$ identical free-fermion chains, each with $R$ sites and connected to a common central site $0$, described by the Hamiltonian
\begin{equation}
\hat{H}_F = -  J_0 \sum_{i=1}^{N} \hat{c}_0^{\dagger} \hat{c}_{i, 1} -J \sum_{i=1}^{N} \sum_{j=1}^{R-1} \hat{c}_{i,j}^{\dagger} \hat{c}_{i, j+1} + \text{h.c.},
\label{eq:fermion_hamil}
\end{equation}
where $\hat{c}_0$ annihilates a fermion at the center, $\hat{c}_{i,j}$ annihilates a fermion on the $i$th leg at the $j$th site, $J_0$ is the hopping between the central site and the first site of each leg, and $J$ is the hopping along the legs.

The fermions at a given distance $j$ from the center have a symmetric mode $\hat{\alpha}_j \propto \sum_{i=1}^{N} \hat{c}_{i,j}$ and $N-1$ orthogonal modes $\hat{\beta}_{k,j} \propto \sum_{i=1}^{N} e^{{\rm i} \frac{2\pi}{N} k j} \hat{c}_{i,j}$, $k=1,2,\dots,N-1$. Due to the permutation symmetry of the legs, the Hamiltonian cannot mix these modes, taking the form
\begin{equation}
    \hat{H}_F = -\sum_{j=0}^{R-1} t_j \hat{\alpha}_j^{\dagger} \hat{\alpha}_{j+1} -J \sum_{k=1}^{N-1} \sum_{j=1}^{R-1} \hat{\beta}_{k,j}^{\dagger} \hat{\beta}_{k,j+1} + \text{h.c.}, 
    \label{eq:fermion_modes}
\end{equation}
where $\hat{\alpha}_0 \coloneqq \hat{c}_0$, $t_0 = \sqrt{N} J_0$, and $t_{j>0} = J$. Thus, the central mode is coupled only to a symmetric mode and the other modes form decoupled chains. 

Starting from the vacuum state where all sites are empty, an incoherent pump $\smash{\hat{c}_0^{\dagger}}$ populates the symmetric modes while the other modes remain unoccupied, resulting in the steady state
\begin{equation}
\ket{\psi} = \prod_{j} \hat{\alpha}_{j}^{\dagger} \ket{\rm vac},
\end{equation}
In the Fock basis this takes the form 
\begin{equation}
\ket{\psi} \propto \prod_{j} (\ket{10 \cdots 0} + \ket{010 \cdots} + \ket{0 \cdots 01})_j.
\end{equation}
which corresponds to a rainbow of fermionic $W$ states at all distances $j$ from the center, as illustrated by rings in Fig.~\ref{Fig1}(a). The different rings, however, are not entangled.

Note that the protocol works for any number of legs and rings as long as $\hat{H}_F$ conserves the total occupation of the symmetric modes and the total particle number. In particular, one can have nonuniform or longer-range hopping on each leg, as well as hopping between legs, while preserving the rotational symmetry. Similarly, fermion interactions that do not transfer population between the $\alpha$ and $\beta$ modes are allowed, e.g., central density-density interactions of the form $\smash{\hat{n}_0 \sum_{i=1}^N \hat{n}_{i,1}}$, where $\hat{n} \coloneqq \hat{c}^{\dagger} \hat{c}$.

While this product of $W$ states may be accessible in a limited set of fermionic cold-atom setups \cite{Wurtz2009, Corman2019}, most of the experimental platforms for quantum information processing are qubit based. Mapping the physics to locally interacting qubits is challenging as the setup is not one dimensional. However, as we discuss below, not only is such a mapping feasible, but more importantly, it gives rise to a much richer class of multipartite entangled states.

\section{Qubit analog}
\subsection{$XY$ star}

The most straightforward qubit analog of the fermionic setup replaces each fermion site by a qubit, the central incoherent pump by a spin raising dissipator $\hat{\sigma}_0^+$, and the hopping terms by exchange ($XY$) interactions, resulting in the spin Hamiltonian
\begin{equation}
\hat{H}_{XY} = J_0 \hat{\sigma}_0^+ \sum_{i=1}^{N} \hat{\sigma}_{i,1}^- + J \sum_{i=1}^{N} \sum_{j=1}^{R-1} \hat{\sigma}_{i, j}^+ \hat{\sigma}_{i,j+1}^- + \text{h.c.},
\label{eq:qubit_analog}
\end{equation} 
where $\hat{\sigma}$'s are the on-site Pauli operators. However, this is not equivalent to the original fermion model. Even though for $N=2$ the setup is one dimensional and the Hamiltonian does indeed map to Eq.~\eqref{eq:fermion_hamil} by a standard Jordan-Wigner transformation, the dissipator mediates nonlocal fermion interactions, $\hat{\sigma}_0^+ = \hat{P} \hat{c}_0^{\dagger}$, where $\hat{P}$ is the number parity of one of the legs \cite{Dutta2020}. More generally, one can start from the central qubit and go through the legs one by one, yielding the transformations
\begin{equation}
    \hat{c}_0 = \hat{\sigma}_0^- , \quad \hat{c}_{i,j} = \hat{\sigma}_0^z \, \hat{P}^<_i \Bigg( \prod_{j^{\prime}=1}^{j-1} \hat{\sigma}_{i,j^{\prime}}^z \!\Bigg) \, \hat{\sigma}_{i,j}^- \;,
    \label{eq:JW}
\end{equation}
where $\hat{P}^<_i \coloneqq \prod_{i^{\prime} = 1}^{i-1} \hat{P}_{i^{\prime}}$ and $\hat{P}_i$ is the parity of the $i$th leg, $\hat{P}_i \coloneqq \prod_{j=1}^R\hat{\sigma}_{i,j}^z$. Using these transformations in Eq.~\eqref{eq:qubit_analog} gives
\begin{equation}
    \hat{H}_{XY} = -J_0 \hat{c}_0^{\dagger} \sum_{i=1}^N \hat{P}^<_i \hat{c}_{i,1} - J \sum_{i=1}^N \sum_{j=1}^{R-1} \hat{c}_{i,j}^{\dagger} \hat{c}_{i,j+1} + \text{h.c.} .
    \label{eq:XY_fermion}
\end{equation}
Due to the presence of the leg parities in the first term, the fermions interact nonlocally and lose the permutation symmetry. As a result, the $\alpha$ and $\beta$ modes can mix and the incoherent pump $\smash{\hat{c}_0^{\dagger}}$ simply populates all the fermion modes, leading to the product state $\ket{\uparrow \cdots \uparrow}$.

\subsection{$W$ rainbow with dynamic coupling}

\begin{figure}[h]
\includegraphics[width=\columnwidth]{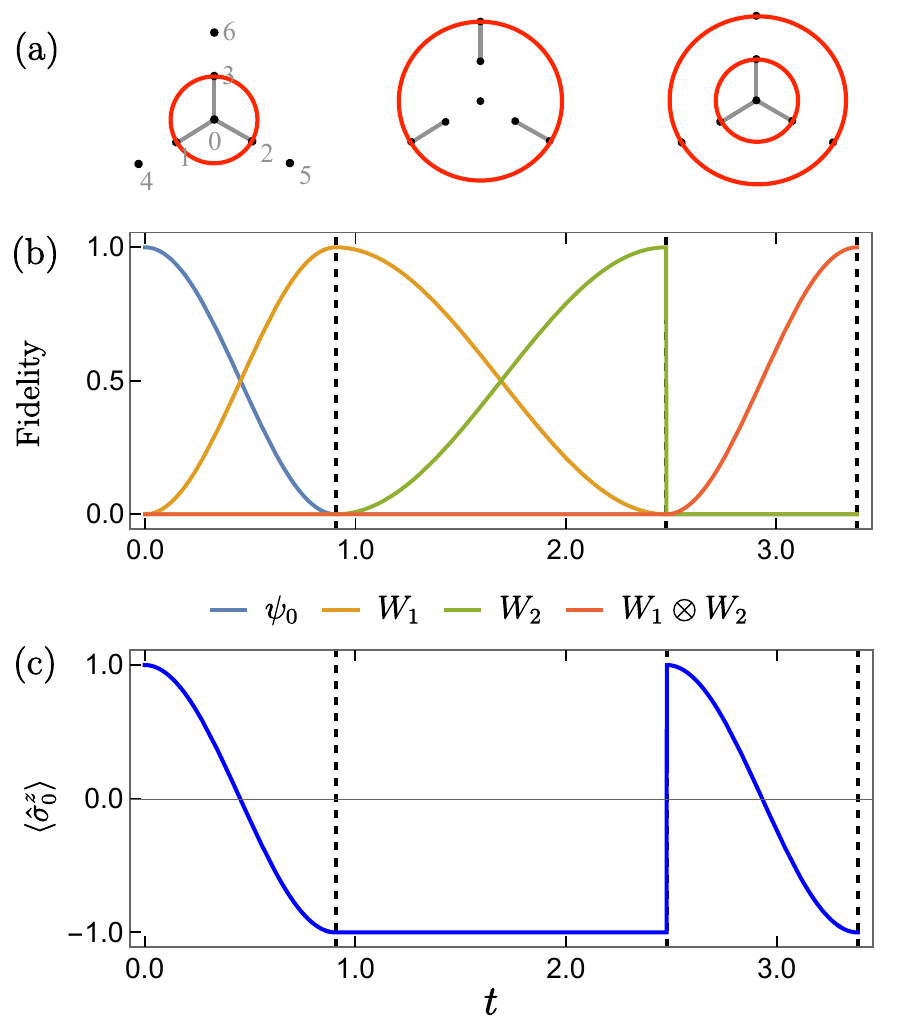}
\caption{(a) By selectively turning on the exchange coupling between two successive rings and exciting the central spin at appropriate times, one can sequentially produce a $W$ state on all rings. (b) Fidelity, given by the overlap with the respective states, showing the sequential generation and transfer of the $W$ states. The grid lines correspond to the times at which couplings are switched on/off. (c) Evolution of the $z$ component of the central spin, showing two excitation pulses. 
}
\label{Fig2}
\end{figure}

Although the many-body spin model in Eq.~\eqref{eq:qubit_analog} does not reduce to the free fermion model in Eq.~\eqref{eq:fermion_hamil}, they are equivalent in the single-excitation sector, where the parity strings in Eq.~\eqref{eq:XY_fermion} become identity. Using this correspondence, one can produce a rainbow of $W$ states of the qubits by dynamically varying the exchange couplings, such that at any instant, only the bonds between a given pair of rings with a single excitation are turned on. Under such conditions, a $W$ state initially on ring $j$ is fully transferred to ring $j+1$ in a time $\Delta t = \pi/(2J)$. Similarly, the central bonds alone transfer an excitation from site $0$ to a $W$ state on ring $1$ in a time $\Delta t_0 = \pi/(2\sqrt{N} J_0)$. Thus, one can transfer a single excitation of the central qubit to a $W$ state on the outermost ring by sequentially turning on the bonds at increasing distances for specific durations over a total time $T_R = \Delta t_0 + (R-1) \Delta t$. This process can also be repeated to generate $W$ states successively on all the inner rings, producing a rainbow, as illustrated in Fig.~\ref{Fig2} for $3$ legs and $2$ rings.

The advantage of this protocol is that it requires only local pairwise exchange coupling, which arises naturally in several experimental platforms. Most notably, in superconducting circuits one can capacitively couple transmon qubits in designer planar geometries \cite{Krantz2019, Ma2019, Liang2023, Karamlou2024}. However, the protocol requires synchronous switching on and off of selected couplings for precise time intervals, which can be experimentally challenging owing to flux crosstalk, pulse distortions, and residual interactions \cite{Zhao2022, Barrett2023, Li2025_PRA, Andersen2025}. More importantly, it only gives an array of disjoint $W$ states. As we show below, with one or few ancilla qubits, one can recover the full fermionic dynamics using static coupling. This not only stabilizes a much richer class of entangled states, but also enables nonlocal encoding and recovery of symmetry-protected quantum information with single-qubit operations.

\section{Fermion physics with ancilla}
 
It is known that a local mapping between fermions and qubits is possible on tree structures by introducing one or more ancilla spins at the branch points \cite{Backens2019}. The essential idea is to use the ancilla degrees of freedom to locally encode the fermionic anticommutation instead of using nonlocal string operators \cite{Verstraete2005}. This approach was used in Ref.~\cite{Cramp2013} for a three-leg star geometry to explore connections between an $XY$ model and a topological Kondo model. In our dissipative setup, the same mapping gives rise to highly structured multipartite entanglement.

\subsection{Two legs: rainbow and rainbow-cat states}

Without additional degrees of freedom, the nonlocal parity operators in Eq.~\eqref{eq:XY_fermion} arise from having to satisfy anticommutation between the fermion modes living on different legs [Eq.~\eqref{eq:JW}]. For two legs one can circumvent this problem by using two anticommuting Pauli operators of a single ancilla qubit $a$ in the transformations,
\begin{align}
\hat{c}_0     &= \hat{\sigma}_0^- \, ,
\label{eq:2leg_c0}\\
\hat{c}_{1,j} &= \hat{\sigma}_0^z \, \hat{\sigma}_a^x \, \left(\prod_{k=1}^{j-1} \hat{\sigma}_{1,k}^z \right) \hat{\sigma}_{1,j}^- \, ,
\label{eq:2leg_c1j}\\
\hat{c}_{2,j} &= \hat{\sigma}_0^z \, \hat{\sigma}_a^y \, \left(\prod_{k=1}^{j-1} \hat{\sigma}_{2,k}^z\right) \hat{\sigma}_{2,j}^- \, . \label{eq:2leg_c2j}
\end{align}
Under this map, both the incoherent pump $c_0^{\dagger}$ and the fermion Hamiltonian $\smash{\hat{H}_F}$ in Eq.~\eqref{eq:fermion_hamil} remain local in terms of the qubits, with
\begin{equation}
    \hat{H}_F = J_0   \hat{\sigma}_0^+ \big(\hat{\sigma}_a^x \hat{\sigma}_{1,1}^- + \hat{\sigma}_a^y \hat{\sigma}_{2,1}^- \big)  + J \sum_{i=1}^2 \sum_{j=1}^{R-1} \hat{\sigma}_{i, j}^+ \hat{\sigma}_{i,j+1}^- + \text{h.c.} .
    \label{eq:HF_2leg}
\end{equation}
Comparing this expression with the pure $XY$ Hamiltonian in Eq.~\eqref{eq:qubit_analog} shows the cost of locality is that the central exchange coupling is mediated by different components of the ancilla. Later we will discuss a protocol to engineer such mediated coupling by modulating suitable pairwise interactions among the central qubits.

An important feature of this mapping is that the ancilla is an extra degree of freedom, so any state of the form $\ket{\phi}_a \ket{\downarrow \cdots \downarrow}$ is a vacuum state of the fermions. Starting from such a state, the incoherent pump $\smash{c_0^{\dagger}}$ populates the symmetric fermion modes, yielding the final state
\begin{equation}
    \ket{\psi} = \hat{\alpha}_0^{\dagger} \hat{\alpha}_1^{\dagger} \dots \hat{\alpha}_R^{\dagger} \, \ket{\phi}_a \ket{\downarrow \cdots \downarrow} \, .
\end{equation}
Since $\hat{\alpha}_j$ acts on a state where all of the spins inside the $j$th ring are $\downarrow$, the parity strings in Eqs.~\eqref{eq:2leg_c1j} and \eqref{eq:2leg_c2j} give unity and we can write
\begin{equation}
    \ket{\psi} = \hat{\sigma}_0^+ \, \hat{B}_1 \hat{B}_2 \cdots \hat{B}_R \, \ket{\phi}_a \ket{\downarrow \cdots \downarrow} \, ,
    \label{eq:2leg_finalstate}
\end{equation}
where $\hat{B}_j \coloneqq (\hat{\sigma}_a^x \hat{\sigma}_{1,j}^+ +  \hat{\sigma}_a^y \hat{\sigma}_{2,j}^+) / \sqrt{2}$ creates a delocalized excitation on the $j$th ring while entangling the two spins with the ancilla. These operators do not commute with each other, so their ordering matters.

\subsubsection{Rainbow states}

Equation~\eqref{eq:2leg_finalstate} shows how the dissipative dynamics encodes the initial state of the ancilla into a nonlocally entangled steady state. For $\ket{\phi}_a = \ket{\uparrow}_a$, each application of $\smash{\hat{B}_j}$ flips the ancilla spin and produces a Bell pair between the mirror conjugate sites $(1,j)$ and $(2,j)$. Consequently, the final state has a rainbow of Bell pairs,
\begin{equation}
    \ket{\psi} \propto \ket{R_+} = \ket{+}_{R}\ket{-}_{R-1} \cdots \ket{(-)^{R-1}}_1
    \label{eq:R+}
\end{equation}
where $\ket{\pm}_{j} \coloneqq (\ket{\uparrow_{1,j} \downarrow_{2,j}} \pm {\rm i} \ket{\downarrow_{1,j} \uparrow_{2,j}})/\sqrt{2}$. Similarly, for $\ket{\phi}_a = \ket{\downarrow}_a$, the steady state is proportional to
\begin{equation}
    \ket{R_-} = \ket{-}_{R}\ket{+}_{R-1} \cdots \ket{(-)^{R}}_1. 
    \label{eq:R-}
\end{equation}
As we discussed before, preparing such states has drawn significant interest due to their long-range pairwise entanglement \cite{Alkurtass2014, Pitsios2017, Pocklington2022, Dutta2024}. In the present setup, they are autonomously stabilized by symmetry, local interactions, and a single incoherent pump, as sketched in Fig.~\ref{Fig1}(c). Moreover, as the symmetric fermion modes are occupied in both $\ket{R_+}$ and $\ket{R_-}$, they remain stable even if one turns off the central coupling $J_0$ involving the ancilla.
 
\subsubsection{Rainbow cat: GHZ state of Bell pairs}

By varying the initial state of the ancilla, one can also prepare an arbitrary superposition of $\smash{\ket{R_\pm}}$. To see this, consider $\ket{\phi}_a = (\ket{\uparrow}_a + \ket{\downarrow}_a) / \sqrt{2}$ and an even number of rings, for which the steady state is 
\begin{equation}
\ket{\psi} = \frac{1}{\sqrt{2}} \ket{\uparrow}_0 \big( \ket{\uparrow}_a \ket{R_+} + \ket{\downarrow}_a \ket{R_-} \big).
\end{equation}
Applying a $\pi/4$ pulse on the ancilla gives
\begin{equation}
    \ket{\psi} \propto (\ket{\uparrow}_a - \ket{\downarrow}_a) \ket{R_+} + (\ket{\uparrow}_a + \ket{\downarrow}_a) \ket{R_-}.
\end{equation}
A subsequent measurement of $\hat{\sigma}^z_a$ projects the leg qubits to $\ket{R_+} \pm \ket{R_-}$. From Eqs.~\eqref{eq:R+} and \eqref{eq:R-}, such a cat state can be thought of a GHZ state of Bell pairs, where each ring is either $\ket{+}$ or $\ket{-}$. Our setup provides a natural way to prepare such states using only local operations.

GHZ states have been of long-standing interest as they allow for Heisenberg-limited sensing with a precision of $O(1/N)$ \cite{Bollinger1996, Leibfried2004, Toth2014, Degen2017, Eldredge2018, Omran2019, Cao2024}. The enhanced sensitivity stems from the two parts of the superposition acquiring a phase difference proportional to $N$ under a suitable field. For a standard $N$-qubit GHZ state, this is simply a bias in the computational basis. For our rainbow-cat state, the two types of Bell pairs are distinguished by the field 
\begin{equation}
    \hat{V}_j = {\rm i} \big(\hat{\sigma}_{1,j}^-\hat{\sigma}_{2,j}^+ - \hat{\sigma}_{1,j}^+\hat{\sigma}_{2,j}^- \big) \,,
\end{equation}
with $\smash{\hat{V}_j \ket{\pm}_j = \pm \ket{\pm}_j}$. This represents an antisymmetric exchange between $(1,j)$ and $(2,j)$. As the Bell pairs on successive rings alternate between $\ket{\pm}$ [Eqs.~\eqref{eq:R+} and \eqref{eq:R-}], one obtains Heisenberg-limited sensing for the field $\smash{\hat{V} = \sum_{j=1}^R (-1)^j \epsilon_j \hat{V}_j}$, where the amplitudes $\epsilon_j$ are comparable (more details in Appendix \hyperref[app:rainbow_cat]{A}). While such long-range coupling may not arise naturally, it can be engineered in various controllable platforms \cite{Hung2016, Wang2019, Kotibhaskar2024, jiao2026rydberg}. One can also convert the rainbow-cat states to standard GHZ states of $2N$ qubits by applying two-qubit gates on $(1,j)$ and $(2,j)$ that map $\ket{+}$ to $\ket{\uparrow \uparrow}$ and $\ket{-}$ to $\ket{\downarrow \downarrow}$.

\subsection{Three legs: $W$ and AKLT states}
For three legs a single ancilla qubit is still sufficient to encode the fermionic anticommutation, extending the two-leg transformations in Eqs.~\eqref{eq:2leg_c0}-\eqref{eq:2leg_c2j} to
\begin{equation}
    \hat{c}_0     = \hat{\sigma}_0^- \, , 
    \quad
    \hat{c}_{i,j} = \hat{\sigma}_0^z \, \hat{\sigma}_a^i \, \left(\prod_{k=1}^{j-1} \hat{\sigma}_{i,k}^z \right) \hat{\sigma}_{i,j}^- \, , 
    \label{eq:3leg}
\end{equation}
where $i=1,2,3$ and $\hat{\sigma}^1 \coloneqq \hat{\sigma}^x$, $\hat{\sigma}^2 \coloneqq \hat{\sigma}^y$, $\hat{\sigma}^3 \coloneqq \hat{\sigma}^z$. Thus, the Hamiltonian in Eq.~\eqref{eq:fermion_hamil} is realized as
\begin{equation}
    \hat{H}_F = J_0   \hat{\sigma}_0^+ \big(\hat{\sigma}_a^x \hat{\sigma}_{1,1}^- + \hat{\sigma}_a^y \hat{\sigma}_{2,1}^-
    + \hat{\sigma}_a^z \hat{\sigma}_{3,1}^-\big) + \text{h.c.} + \sum_{i=1}^3 \hat{H}_{XY}^{(i)} \, ,
    \label{eq:HF_3leg}
\end{equation}
where $\hat{H}_{XY}^{(i)} \coloneqq J \sum_{j=1}^{R-1} \hat{\sigma}_{i, j}^+ \hat{\sigma}_{i,j+1}^- + \text{h.c.}$. As before, the central exchange coupling is mediated by different components of the ancilla. Starting from a fermionic vacuum state, the incoherent pump $\hat{\sigma}_0^+$ produces the steady state
\begin{equation}
    \ket{\psi} = \hat{\sigma}_0^+ \, \hat{A}_1 \hat{A}_2 \cdots \hat{A}_R \, \ket{\phi}_a \ket{\downarrow \cdots \downarrow} \, ,
    \label{eq:3leg_finalstate}
\end{equation}
where $\hat{A}_j \coloneqq (\hat{\sigma}_a^x \hat{\sigma}_{1,j}^+ +  \hat{\sigma}_a^y \hat{\sigma}_{2,j}^+ +  \hat{\sigma}_a^z \hat{\sigma}_{3,j}^+) / \sqrt{3}$ creates a delocalized excitation on the $j$th ring. The different rings are entangled through the common ancilla.

\subsubsection{W states}

Although the rings are entangled, one can project the outermost ring to a $W$ state by a suitable parity measurement. To see this, first consider a single ring ($R=1$) and $\ket{\phi}_a = u \ket{\uparrow}_a + v \ket{\downarrow}_a$, for which the steady state is
\begin{equation}
    \ket{\psi} = \ket{\uparrow}_0  \big(\ket{\uparrow}_a \ket{W^+} + \ket{\downarrow}_a \ket{W^-} \big) 
    \label{eq:N3R1}
\end{equation}
with
\begin{align}
    \ket{W^+} \coloneqq &\; v \ket{\uparrow \downarrow \downarrow} - {\rm i}v \ket{\downarrow \uparrow \downarrow} + u \ket{\downarrow \downarrow \uparrow} \, , \\
    \ket{W^-} \coloneqq &\; u \ket{\uparrow \downarrow \downarrow} + {\rm i}u \ket{\downarrow \uparrow \downarrow} - v \ket{\downarrow \downarrow \uparrow} \, .
\end{align}
Here, the three spins correspond to the three legs, respectively. From Eq.~\eqref{eq:N3R1}, a measurement of $\hat{\sigma}^z_a$ collapses the ring onto $\ket{W^{\pm}}$, which are $W$ states for $|u| = |v|$. The relative phase of $u$ and $v$ controls the manifold of these $W$ states. The projected state is stable if one turns off the coupling $J_0$. One can also deterministically convert $\ket{W^{\pm}}$ to the canonical $W$ state with equal coefficients by applying single-qubit phase rotations.

The same approach generalizes to multiple rings. From Eq.~\eqref{eq:3leg_finalstate}, acting $\hat{\sigma}_0^+ \hat{A}_R$ on the initial state gives
\begin{equation}
    \ket{\psi^{\prime}} = \ket{\uparrow}_0 \ket{\downarrow \downarrow \downarrow}_1 \cdots \ket{\downarrow \downarrow \downarrow}_{R-1}   \big(\ket{\uparrow}_a \ket{W^+}_R + \ket{\downarrow}_a \ket{W^-}_R \big) .
\end{equation}
Every subsequent application of $\hat{A}_j$ with $j < R$ flips the parity $\smash{\hat{\Pi} = \hat{\sigma}^z_a \prod_{j=1}^{R-1} \hat{\sigma}^z_{3,j}}$. Therefore, the steady state has the structure
\begin{equation}
    \ket{\psi} = \ket{\psi^+}_{\text{inner}} \ket{W^+}_R + \ket{\psi^-}_{\text{inner}}\ket{W^-}_R \, ,
\end{equation}
where $\hat{\Pi} \ket{\psi^{\pm}}_{\text{inner}} = \pm \ket{\psi^{\pm}}_{\text{inner}}$. Measuring this parity projects the outermost ring onto either $\ket{W^+}$ or $\ket{W^-}$, which are themselves set by the initial state of the ancilla. Such multiqubit parity measurements are a key ingredient in quantum information processing \cite{Fowler2012, Bravyi2016, Litinski2019} and have been realized on several experimental platforms \cite{Blumoff2016, VanDam2019, Egan2021, Hilder2022, Finkelstein2024}. The conditional inner states are given by
\begin{align}
    & \hspace{-0.8em} \ket{\psi^+}_{\text{inner}} = \ket{\uparrow}_0 \hat{A}_1 \!\cdots\! \hat{A}_{R-1} \, \ket{\uparrow}_a \! \ket{\downarrow \downarrow \downarrow}_1 \!\cdots \ket{\downarrow \downarrow \downarrow}_{R-1} , \\
    & \hspace{-0.8em} \ket{\psi^-}_{\text{inner}} = \ket{\uparrow}_0 \hat{A}_1 \!\cdots\! \hat{A}_{R-1} \, \ket{\downarrow}_a \! \ket{\downarrow \downarrow \downarrow}_1 \!\cdots \ket{\downarrow \downarrow \downarrow}_{R-1} ,
\end{align}
which are of the same form as Eq.~\eqref{eq:3leg_finalstate} for $R-1$ rings. Thus, turning off the coupling to the $R$th ring after the measurement ensures the collapsed state is stable.

\subsubsection{AKLT steady state}
The full steady state in Eq.~\eqref{eq:3leg_finalstate} has exactly one of the three legs excited on each ring, encoding effective spin-$1$  degrees of freedom. Expanding the operator product yields the following state of the ancilla and leg qubits,
\begin{equation}
\ket{\Psi} = \frac{1}{3^{R/2}} \sum_{l_1, \dots, l_R = 1}^3 \!\big(\hat{\sigma}^{l_1}_a \, \hat{\sigma}^{l_2}_a \cdots \hat{\sigma}^{l_R}_a \ket{\phi}_a \big) \otimes \ket{l_1, l_2, \cdots, l_R} ,
\label{eq:AKLT_mps}
\end{equation}
where $l_j$ denotes the excited leg on ring $j$. This is an MPS of uniform bond dimension $D=2$ where the bulk tensors are given by Pauli matrices, as sketched in Fig.~\ref{Fig1}(d). Up to boundary conditions, it coincides with the AKLT state \cite{AKLT1987} if one identifies the excitations $\ket{1}$, $\ket{2}$, and $\ket{3}$ of a ring as the Cartesian basis states of the effective spin-$1$ \cite{Edmunds2025}. The corresponding spin-1 generators describe antisymmetric exchange between pairs of legs, 
\begin{align}
    \hat{S}^x_j &= {\rm i} \big( \hat{\sigma}^+_{3,j} \hat{\sigma}^-_{2,j} - \hat{\sigma}^+_{2,j} \hat{\sigma}^-_{3,j} \big) \, , 
    \label{eq:AKLT_Sx} \\
    \hat{S}^y_j &= {\rm i} \big( \hat{\sigma}^+_{1,j} \hat{\sigma}^-_{3,j} - \hat{\sigma}^+_{3,j} \hat{\sigma}^-_{1,j} \big) \, , 
    \label{eq:AKLT_Sy} \\
    \hat{S}^z_j &= {\rm i} \big( \hat{\sigma}^+_{2,j} \hat{\sigma}^-_{1,j} - \hat{\sigma}^+_{1,j} \hat{\sigma}^-_{2,j} \big) \, .
    \label{eq:AKLT_Sz}
\end{align}

The AKLT state is a resource for measurement-based quantum information processing \cite{Brennen2008, Miyake2010, Kaltenbaek2010, Smith2023} due to its Haldane SPT order, which is protected by a dihedral symmetry of $\pi$ rotations about orthogonal spin-$1$ axes \cite{Pollmann2012}. In our encoded spin-$1$ basis, these rotations correspond to single-qubit phase gates: $\smash{e^{{\rm i} \pi \hat{S}^x_j} = -\hat{\sigma}^z_{1,j}}$, $\smash{e^{{\rm i} \pi \hat{S}^z_j} = -\hat{\sigma}^z_{3,j}}$. Although these physical rotations commute, their action on the MPS is equivalently implemented by anticommuting spin-$1/2$ rotations acting on the virtual bonds of the $j$th tensor, $\hat{\sigma}^x_a$ and $\hat{\sigma}^z_a$, respectively. This nontrivial projective representation is the hallmark of a Haldane SPT order and leads to fractionalized spin-$1/2$ edge degrees of freedom, realized explicitly by the ancilla in our setup. More generally, the MPS is SO($3$) symmetric \cite{Tu2008}: rotating all the spin-1 rings and the final ancilla is equivalent to rotating $\ket{\phi}_a$ by the same angle. 

\begin{figure}[ht]
\includegraphics[width=\columnwidth]{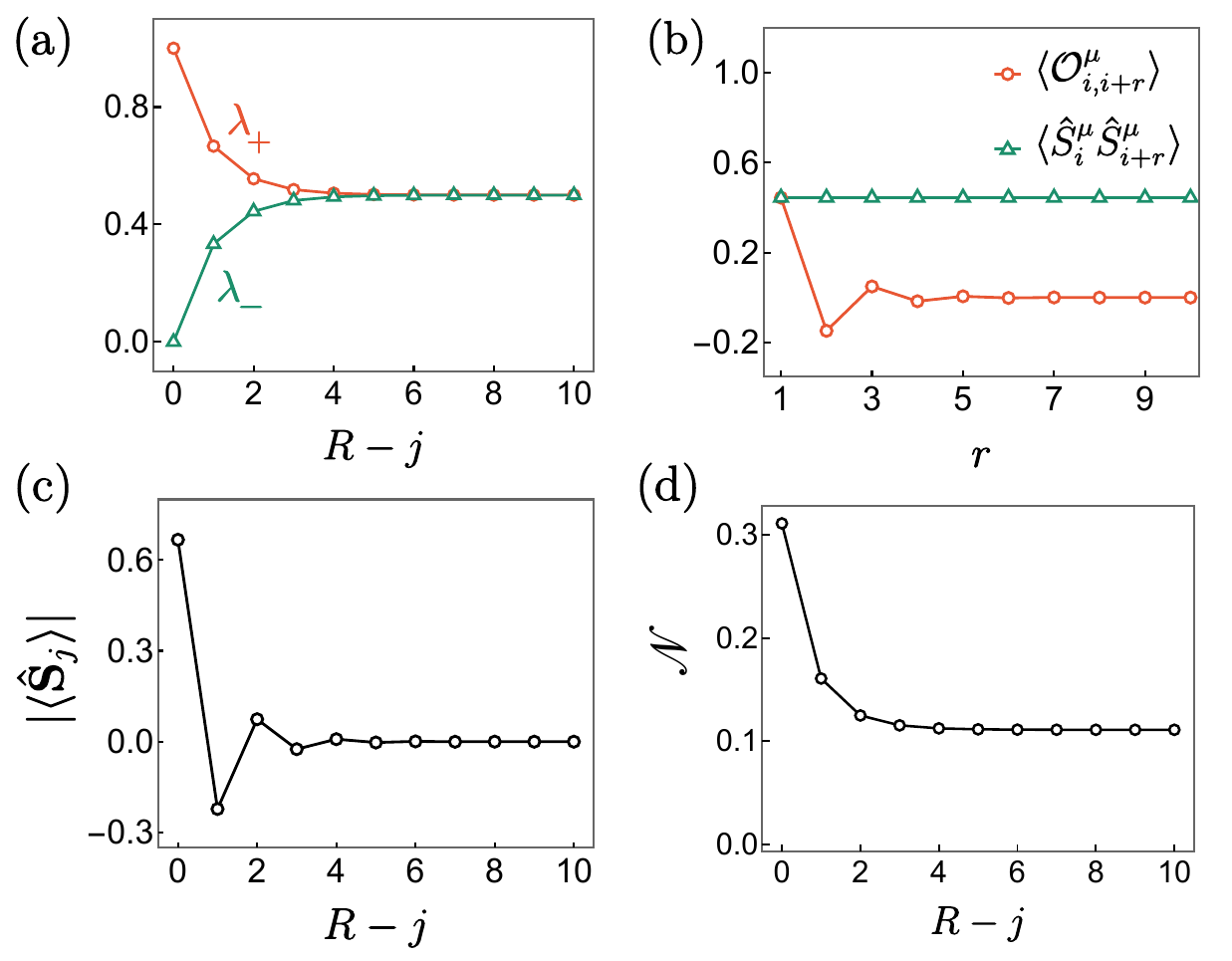}
\caption{
   Properties of the AKLT steady state obtained for $3$ legs and $R$ rings. (a) Entanglement spectrum for a bipartition across the $j$th and $(j+1)$th ring, showing the twofold bulk degeneracy characteristic of a Haldane SPT order. (b) Short-range spin correlations and long-range string order [Eq.~\eqref{eq:string_order}]. (c) Localized, staggered magnetization of the spin-$1$ rings, showing the spin-$1/2$ edge degree of freedom. (d) Negativity between adjacent rings, approaching $1/9$ in the bulk.
}
\label{fig:AKLT}
\end{figure}

A signature of the Haldane SPT order is a twofold degeneracy in the bulk entanglement spectrum \cite{Pollmann2010}. In our star network, a bipartition between the ancilla and the first $j$ rings on one side and the outer $R-j$ rings on the other has two Schmidt eigenvalues, $\lambda_\pm= \frac{1}{2} ( 1 \pm 3^{j-R} )$ (see Appendix \hyperref[app:AKLT]{B}), that both approach $1/2$ exponentially with distance from the outer boundary with the AKLT correlation length $\xi = 1/ \ln 3$ \cite{Smith2023, Fan2004, Geraedts2010}, as shown in Fig.~\ref{fig:AKLT}(a). Another characteristic feature is a long-range antiferromagnetic string order \cite{denNijs1989, Schollwck2011, Smith2023, Edmunds2025},
\begin{equation}
    \mathcal{O}^\mu_{i,j} \coloneqq -\left\langle \hat{S}_i^\mu \prod_{k=i+1}^{j-1}e^{i\pi \hat{S}_k^\mu} \hat{S}_j^\mu \right\rangle =\frac49 \, 
    \label{eq:string_order}
\end{equation}
$\forall \, i<j$ and $\mu = x,y,z$, whereas conventional spin correlations are short ranged, $\smash{\langle \hat{S}_i^\mu \hat{S}_j^\mu\rangle =\frac43 \left(-\frac13\right)^{j-i}}$ [Fig.~\ref{fig:AKLT}(b)]. Remarkably, these expressions hold for arbitrary $R$ and $\ket{\phi}_a$ (see Appendix \hyperref[app:AKLT]{B}). Using Eqs.~\eqref{eq:AKLT_Sx}-\eqref{eq:AKLT_Sz}, the string order can be expressed as a nonlocal correlation among the physical qubits on our star network.

The exact MPS structure also allows efficient calculation of the reduced density matrix of a subset of rings. In particular, if the initial state of the ancilla is described by a Bloch vector $\mathbf{r}$, the density operator of the $j$th ring in steady state is (see Appendix \hyperref[app:AKLT]{B})
\begin{equation}
    \hat{\rho}_j = \frac{1}{3} \left[ \hat{1} + \left( \! - \frac13 \right)^{\! R-j} \! \mathbf{r} \cdot \mathbf{\hat{S}}_j \right] ,
\end{equation}
where $\mathbf{\hat{S}}_j \coloneqq (\hat{S}^x_j, \hat{S}^y_j, \hat{S}^z_j)$. As the spin-$1$ generators are offdiagonal in the leg basis, each ring has equal excitation probability on all three legs. However, the coherences are set by the initial ancilla state, decaying exponentially into the bulk. Thus, the spin-$1$ magnetization is also localized on the outermost ring, $\smash{\langle \mathbf{\hat{S}}_j \rangle = \frac23 (- \frac13)^{R-j} \mathbf{r}}$ [Fig.~\ref{fig:AKLT}(c)]. In fact, $\smash{\langle \hat{\boldsymbol\sigma}_a / 2 + \sum_{j=1}^R \mathbf{\hat{S}}_j \rangle = \mathbf{r}/2}$, which shows the initial ancilla spin is distributed over the spin-1 rings, reflecting a spin-$1/2$ edge degree of freedom \cite{Nakano2019}.

Similarly, the entanglement between pairs of rings can be quantified by the negativity \cite{Vidal2002} of their reduced density matrix. While it approaches $1/9$ for adjacent rings in the bulk \cite{Fan2007}, as shown in Fig.~\ref{fig:AKLT}(d), it vanishes for nonadjacent rings \cite{Fan2007, Santos2011}, despite the persistence of long-range string order. This highlights the multipartite nature of the entanglement generated by our protocol, which is not captured by pairwise negativity.

The AKLT state has been realized using photonic systems \cite{Kaltenbaek2010}, superconducting qubits \cite{Chen2023, Smith2023}, trapped-ion qutrits \cite{Edmunds2025}, and superconducting transmon qutrits \cite{Kumaran2026}. While some qubit-based approaches rely on probabilistic projections onto the spin-$1$ subspace \cite{Chen2023}, deterministic measurement-assisted \cite{Smith2023} and sequential \cite{Edmunds2025} protocols have also been demonstrated. In contrast, our scheme generates an exact AKLT state through autonomous evolution under nearest-neighbor couplings and local dissipation, without requiring gate sequences, postselection of measurement outcomes, or qutrit hardware. Moreover, it also produces a larger family of SO($N$)-symmetric MPS with similar properties, as we discuss below.

\subsection{More legs: $W$ state and SO($N$)-symmetric MPS}

For $N$ legs, our approach to encode fermions requires $N$ mutually anticommuting, Hermitian ancilla operators that satisfy the Clifford algebra $\{ \hat{\Gamma}^{\mu}, \hat{\Gamma}^{\nu} \} = 2 \delta_{\mu, \nu}$. The resulting transformations are given by
\begin{equation}
    \hat{c}_0     = \hat{\sigma}_0^- \, , 
    \quad
    \hat{c}_{i,j} = \hat{\sigma}_0^z \, \hat{\Gamma}^i \, \left(\prod_{k=1}^{j-1} \hat{\sigma}_{i,k}^z \right) \hat{\sigma}_{i,j}^- \, ,
    \label{eq:Nleg}
\end{equation}
$i=1,\dots,N$. The Clifford generators admit a minimal representation of dimension $2^{\lfloor N/2 \rfloor}$, which can be realized using $\lfloor N/2 \rfloor$ ancilla qubits. For instance, for a $5$-leg star, one can use two ancilla qubits $a$ and $b$ with
\begin{equation}
\begin{aligned}
\hat{\Gamma}^1 &= \hat{\sigma}^x_a,&
\hat{\Gamma}^2 &= \hat{\sigma}^y_a,\\
\hat{\Gamma}^3 &= \hat{\sigma}^z_a \hat{\sigma}^x_b,&
\hat{\Gamma}^4 &= \hat{\sigma}^z_a \hat{\sigma}^y_b,\\
\hat{\Gamma}^5 &= \hat{\sigma}^z_a \hat{\sigma}^z_b.
\end{aligned}
\end{equation}
This construction readily generalizes to arbitrary $N$. The fermionic Hamiltonian in Eq.~\eqref{eq:fermion_hamil} then maps to
\begin{equation}
    \hat{H}_F = J_0 \bigg( \hat{\sigma}_0^+ \sum_{i=1}^N \hat{\Gamma}^i \hat{\sigma}_{i,1}^- + \text{h.c.} \bigg) + \sum_{i=1}^N \hat{H}_{XY}^{(i)} \, .
    \label{eq:HF_moreleg}
\end{equation}
Starting from no excitation on the leg qubits, the incoherent pump $\hat{\sigma}_0^+$ populates the symmetric fermion modes, leading to a steady state of the form in Eq.~\eqref{eq:3leg_finalstate} with
\begin{equation}
    \hat{A}_j = \frac{1}{\sqrt{N}} \sum_{i=1}^N \hat{\Gamma}^i \hat{\sigma}^+_{i,j} \, .
\end{equation}

\subsubsection{$N$-body $W$ states}

As in the case of three legs, measuring a limited set of parities in the steady state projects the outermost ring to a $W$ state. Take the case of $N=5, R=1$. Initializing the ancilla qubits in $\ket{\phi}_{a b} = \sum_{s_a,s_b = \uparrow, \downarrow} u_{s_a s_b} \ket{s_a, s_b}$ gives
\begin{equation}
    \ket{\psi} = \ket{\uparrow}_0 \sum_{s_a,s_b = \uparrow, \downarrow} \ket{s_a, s_b} \ket{W^{s_a s_b}} \, ,
\end{equation}
where
\begin{align}
    \ket{W^{\uparrow \uparrow}} &= u_{\downarrow \uparrow} (\ket{1} - {\rm i} \! \ket{2}) + u_{\uparrow \downarrow} (\ket{3} - {\rm i} \! \ket{4}) + u_{\uparrow \uparrow} \ket{5} , 
    \label{eq:Wuu} \\
    \ket{W^{\uparrow \downarrow}} &= u_{\downarrow \downarrow} (\ket{1} - {\rm i} \! \ket{2}) + u_{\uparrow \uparrow} (\ket{3} + {\rm i} \! \ket{4}) - u_{\uparrow \downarrow} \ket{5} , 
    \label{eq:Wud} \\
    \ket{W^{\downarrow \uparrow}} &= u_{\uparrow \uparrow} (\ket{1} + {\rm i} \! \ket{2}) - u_{\downarrow \downarrow} (\ket{3} - {\rm i} \! \ket{4}) - u_{\downarrow \uparrow} \ket{5} , 
    \label{eq:Wdu} \\
    \ket{W^{\downarrow \downarrow}} &= u_{\uparrow \downarrow} (\ket{1} + {\rm i} \! \ket{2}) - u_{\downarrow \uparrow} (\ket{3} + {\rm i} \! \ket{4}) + u_{\downarrow \downarrow} \ket{5} .
    \label{eq:Wdd}
\end{align}
Measuring both $\hat{\sigma}^z_a$ and $\hat{\sigma}^z_b$ therefore projects the ring to one of these four $W$ states when the amplitudes $u_{s_a s_b}$ have equal absolute values. The equal-amplitude state $\ket{W_N}$ can be prepared by applying local phase corrections based on the measured parities. 

For $R > 1$, every subsequent application of $\hat{A}_{j < R}$ preserves the parities 
\begin{equation}
    \hat{\Pi}_a \coloneqq \hat{\sigma}_a^z \prod_{j=1}^{R-1} \hat{\sigma}^z_{1,j} \hat{\sigma}^z_{2,j} 
    \;\; \text{and} \;\;
    \hat{\Pi}_b \coloneqq \hat{\sigma}_b^z \prod_{j=1}^{R-1} \hat{\sigma}^z_{3,j} \hat{\sigma}^z_{4,j} \, ,
\end{equation}
while flipping the parity
\begin{equation}
    \hat{\Pi}_{ab} \coloneqq \hat{\sigma}_a^z \hat{\sigma}_b^z \prod_{j=1}^{R-1} \hat{\sigma}^z_{5,j} \, .
\end{equation}
Thus, measuring any two of $(\hat{\Pi}_a, \hat{\Pi}_b, \hat{\Pi}_{ab})$ collapses the outermost ring to one of the $W$ states in Eqs.~\eqref{eq:Wuu}-\eqref{eq:Wdd}. Turning off the coupling to the $R$th ring thereafter freezes the collapsed state.

The same reasoning extends to other values of $N$. Denoting the ancilla qubits as $\hat{\tau}_m$ where $m=1,\dots, \lfloor N/2 \rfloor$, one can measure the $\lfloor N/2 \rfloor$ parities
\begin{equation}
    \hat{\Pi}_m \coloneqq \hat{\tau}^z_m \prod_{j=1}^{R-1} \hat{\sigma}^z_{2m-1,j} \hat{\sigma}^z_{2m,j} 
\end{equation}
to prepare the outermost ring in $\ket{W_N}$ up to known local phase rotations.

\subsubsection{SO($N$)-symmetric MPS}

As in Eq.~\eqref{eq:AKLT_mps}, the joint steady state of the ancilla and leg qubits can be written as 
\begin{equation}
    \ket{\Psi} = \frac{1}{N^{R/2}} \! \sum_{l_1, \dots, l_R = 1}^N \!\!\big(\hat{\Gamma}^{l_1} \, \hat{\Gamma}^{l_2} \cdots \hat{\Gamma}^{l_R} \ket{\phi}_A \!\big) \otimes \ket{l_1, l_2, \cdots, l_R} ,
    \label{eq:SON_mps}
\end{equation}
where $A$ denotes the collection of $\lfloor N/2 \rfloor$ ancilla qubits. This is an MPS of uniform bond dimension $D = 2^{\lfloor N/2 \rfloor}$, which is directly set by the number of legs. For $N > 3$, it realizes a family of SO($N$)-symmetric MPS \cite{Tu2008}, which are distinct from conventional higher-spin AKLT states. For odd $N$, it has a Haldane SPT order and is a resource for measurement-based quantum computation \cite{Wang2017}.

Each ring encodes an $N$-level system with generators describing antisymmetric exchange between pairs of legs,
\begin{equation}
    \hat{L}_j^{p,q} = {\rm i}\left( \hat\sigma^+_{q,j} \hat\sigma^-_{p,j} -\hat\sigma^+_{p,j} \hat\sigma^-_{q,j} \right), \quad p<q.
\end{equation}
The corresponding $\pi$ rotations have a particularly simple representation in the physical qubits,
\begin{equation}
    e^{{\rm i}\pi \hat L_j^{p,q}} =\hat\sigma^z_{p,j} \hat\sigma^z_{q,j}. 
    \label{eq:SON_parity}
\end{equation}
These rotations are equivalently generated by acting on the virtual bonds by $\hat J^{pq}= -{\rm i} [\hat\Gamma^p,\hat\Gamma^q]/4$ \cite{Tu2008, Hakobyan2015}. Thus, as in the three-leg case, commuting physical rotations have anticommuting virtual representatives, demonstrating the nontrivial projective structure that protects fractionalized spinor edge degrees of freedom of dimension $D$ \cite{Tu2008}. In our star network, one such virtual boundary is realized explicitly by the ancilla qubits.

The enlarged spinor structure is also reflected in the bulk entanglement spectrum, which has a $D$-fold degeneracy for odd $N$ \cite{Rao2014}, generalizing the twofold degeneracy of the AKLT state. Another direct generalization is the nonlocal string order \cite{Tu2008, Tu2008-iop},
\begin{equation}
    \mathcal O^{p,q}_{i,j} \coloneqq -\left\langle \hat L_i^{p,q} \prod_{k=i+1}^{j-1} e^{i\pi\hat L_k^{p,q}} \hat L_j^{p,q} \right\rangle = \frac4{N^2},
\end{equation}
for every $i<j$ and $p<q$. In contrast, the conventional two-point correlations decay exponentially,
\begin{equation}
    \left\langle \hat L_i^{p,q} \hat L_j^{p,q} \right\rangle = -\frac4{N^2} \left(1 - \frac{4}{N}\right)^{j-i-1}.
\end{equation}
Both expressions hold exactly for arbitrary $R$ and $\ket{\phi}_A$ (see Appendix \hyperref[app:SON]{C}). Crucially, the intermediate string operators involve only products of single-qubit partities on two selected legs [Eq.~\eqref{eq:SON_parity}], making this hidden order directly expressible in terms of physical qubit observables.

For even $N$, the Clifford algebra admits a chirality operator that anticommutes with every MPS tensor, $\hat\Gamma_\chi = \smash{(-{\rm i})^{N/2}\hat\Gamma^1 \hat\Gamma^2 \cdots \hat\Gamma^{N}}$, which leads to a dimerized family of states, rather than the translation-invariant Haldane-type states for odd $N$ \cite{Tu2008}. The initial ancilla state governs the chirality and hence the sector structure of the resulting steady state. Although the generalized string order remains $4/N^2$, the bulk entanglement spectrum depends on the chirality sector. Thus, the parity of $N$ controls a qualitative change in the entanglement structure, despite the common Clifford-matrix description and the persistence of long-range string order.

\subsubsection{Maximally entangled qudits}

The Clifford structure of the steady state also enables a heralded preparation of maximally entangled pairs of qudits. Consider two successive rings $j$ and $j+1$, and measure the $N$ parities $\hat P_{l,j}=\hat\sigma^z_{l,j}\hat\sigma^z_{l,j+1}$, where $l=1,\ldots,N$. Since each ring contains exactly one excitation, obtaining $P_{l,j}=+1$ for every leg implies that the excitations occupy the same leg on both rings. Within this subspace, the MPS tensors on rings $j$ and $j+1$ cancel, $(\hat\Gamma^l)^2=\hat 1$. Consequently, the projected state factorizes as
\begin{equation}
    \ket{\Psi^{\prime}} = \frac1{\sqrt{N}} \ket{\Phi_N}_{j,j+1} \otimes \ket{\Psi_N^{(R-2)}}_{\mathrm{rest}} \, ,
\end{equation}
where
\begin{equation}
    |\Phi_N\rangle_{j,j+1} =\frac1{\sqrt N} \sum_{l=1}^N \ket{l}_j \ket{l}_{j+1} 
\end{equation}
is a maximally entangled state of two $N$-level systems and $\smash{\ket{\Psi_N^{(R-2)}}_{\mathrm{rest}}}$ is the normalized MPS obtained by deleting the two selected rings while retaining the original ancilla state and the order of the remaining rings. The success probability is given by the norm of $\ket{\Psi^{\prime}}$, which is $1/N$. This result holds for arbitrary $N, R, j$, and $\ket{\phi}_A$.

Other measurement outcomes herald a Bell state. Because each ring has one excitation, the only other possibility is that two of the parities, corresponding to legs $p$ and $q$, are $-1$. Then the anticommutation $\{ \hat\Gamma^p, \hat\Gamma^q \} = 0$ gives the Bell state $\smash{\ket{p}_j \ket{q}_{j+1} - \ket{q}_j \ket{p}_{j+1}}$ with probability $2/N^2$ for each pair $p<q$. Thus, every measurement outcome heralds a pure entangled state of the two rings, with the all-positive outcome yielding a maximally entangled pair.

\subsection{Symmetry-protected decoherence-free subspace}

A remarkable feature of our protocol is that the local dissipation does not erase the quantum information initially stored in the ancillas. Instead, this information is coherently encoded into the steady state of the entire network, owing to a set of noncommuting strong symmetries of the Lindbladian \cite{Baumgartner2008, Buca2012, Albert2014, Zhang2020},
\begin{equation}
    \hat U_l = \hat\Gamma^l \prod_{k\ne l} \hat P_k, \qquad l=1,\ldots,N,
    \label{eq:strong_sym_Ul}
\end{equation}
which commute individually with the Hamiltonian $\hat{H}_F$ and the incoherent pump $\hat{\sigma}_0^+$. Moreover, these conserved operators inherit the Clifford algebra, $\smash{ \{ \hat U_l, \hat U_{l^{\prime}} \} =2\delta_{l,l'} }$. Initially, with no excitation on the legs, they reduce to the ancilla operators $\hat\Gamma^l$. In the steady state, their action is distributed over both the ancillas and the leg qubits. Indeed, writing $\ket{\Psi} = \hat M_R |\phi\rangle_A$, we find (Appendix \hyperref[app:sym]{D})
\begin{equation}
    \hat M_R^\dagger \hat M_R = \hat 1, \qquad \hat U_l \hat M_R =\hat M_R \hat\Gamma^l.
\end{equation}
Thus, the dynamics preserves the inner products between initial ancilla states, and $\hat U_l$ acts on the final MPS exactly as $\hat \Gamma^l$ acts on $\ket{\phi}_A$. The $m=\lfloor N/2\rfloor$ ancilla qubits are thereby encoded into a $2^m$-dimensional decoherence-free subspace \cite{Lidar1998}, spanned by a family of entangled steady states. The strong symmetries act as logical operators on this subspace. Although the reduced state of the ancillas generally loses information about their initial state, that information remains accessible through collective observables of the network.

The MPS structure also provides a natural way to manipulate this information through measurements on individual rings, as in measurement-based quantum computation \cite{Brennen2008, Wang2017}. For example, measuring the outermost ring in the state $\ket{l}$ leaves the remaining network in the state $\smash{\hat M_{R-1} \ket{\hat \Gamma^l \phi}_A}$. Thus, each outcome enacts a known Clifford operation on the encoded spinor. More generally, projection onto a superposition $\sum_l n_l \ket{l}$ implements the unitary gate $\smash{\hat\Gamma = \sum_l n_l\hat\Gamma^l}$. Successive measurements can therefore generate spinor rotations, providing measurement-based control of the encoded information \cite{Wang2017}. For $N=3$, these rotations generate the full $SU(2)$ group, allowing arbitrary single-qubit operations \cite{Brennen2008, Miyake2010}, whereas for $N=5$, they allow a limited set of two-qubit operations, including entangling gates \cite{Wang2017}.

Note that the strong symmetries are distinct from the permutation or rotational symmetry among the legs. In particular, they continue to hold in the presence of arbitrary Zeeman fields of the form $\sum_{i,j} h_{i,j} \hat \sigma^z_{i,j}$. In such cases, the quantum information about the initial ancilla state survives the dissipative relaxation, even though the steady states are altered.

\section{Floquet realization}

An experimentally challenging aspect of our setup is to realize the ancilla-mediated exchange coupling at the center of the star, Eqs.~\eqref{eq:HF_2leg}, \eqref{eq:HF_3leg}, and \eqref{eq:HF_moreleg}. Considerable effort has been devoted to engineer such multiqubit interactions due to their importance in generating many-body entanglement. In particular, certain forms of multiqubit interactions have been engineered in superconducting circuits by exploiting nonlinear electrical modes \cite{PhysRevResearch.1.033123} and correlated photons \cite{PhysRevLett.128.190502}, in trapped ions using squeezing operations \cite{PhysRevLett.129.063603} and engineered collective interactions \cite{Andrade2022}, and in ultracold atoms through optical dressing \cite{Luo2025} and global kinetic constraints \cite{4l1s-kkw7}. Here we outline a Floquet engineering \cite{PhysRevX.4.031027} approach to implement the required ancilla-mediated coupling. 

Our approach uses periodically modulated pairwise interactions among the central qubits, such that the stroboscopic dynamics is generated by the desired Hamiltonian at high modulation frequency. We illustrate the protocol for three legs where a single ancilla qubit is sufficient. For two legs one simply has to omit the terms involving the third leg. For $N>3$, the ancilla-mediated coupling involves four or more qubits, which requires higher-order Floquet engineering.

For three legs, consider the following Hamiltonian,
\begin{equation}
    \hat{H}(t) = \hat{H}_{\rm drive}(t) + \hat{H}_{\rm field} + \hat{H}_{\rm legs} \, ,
\end{equation}
where the drive couples the ancilla with the central spins,
\begin{equation}
\begin{aligned}
    \hat{H}_{\rm drive}(t) 
    = &\; g \big( \hat \sigma^y_a \hat{\sigma}_0^+  - {\rm i} \hat \sigma^z_a \hat{\sigma}_{1,1}^+ \big) \, e^{-{\rm i} \Delta t} \\
      & +\sqrt{2} g \big( \hat \sigma^z_a \hat{\sigma}_0^+ - {\rm i} \hat \sigma^x_a \hat{\sigma}_{2,1}^+ \big) \, e^{-{\rm i} 2\Delta t} \\
      & +\sqrt{3} g \big( \hat \sigma^x_a \hat{\sigma}_0^+ - {\rm i} \hat \sigma^y_a \hat{\sigma}_{3,1}^+ \big) \, e^{-{\rm i} 3\Delta t} 
      + {\rm h.c.} \, ,
\end{aligned}
\end{equation}
and the static terms are given by
\begin{align}
    \hat H_{\rm field} &= (g^2/\Delta) \sum_{l=1}^3 (\hat\sigma^z_0 + \hat\sigma^z_{l,1}) \, , \\
    \hat H_{\rm legs}  &= J \sum_{l=1}^3 \sum_{j=1}^{R-1} \hat\sigma^+_{l,j} \hat\sigma^-_{l,j+1} + {\rm h.c.} \, .
\end{align}
The drive is of the form $\hat H_{\rm drive} = \sum_{l=1}^3 \hat H_l e^{-{\rm i} l \Delta t} + {\rm h.c.}$. At high frequency $\Delta \gg g$, the Floquet Hamiltonian governing the stroboscopic evolution is given by \cite{PhysRevX.4.031027}
\begin{equation}
    \hat H_{\rm eff} = \hat{H}_{\rm field} + \hat{H}_{\rm legs} + \sum_{l=1}^3 \frac1{l\Delta} [\hat H_l^{\dagger}, \hat H_l] + O \left( \frac{g^3}{\Delta^2} \right) .
\end{equation}
Using Pauli algebra, each commutator produces the desired ancilla-mediated coupling, $\smash{\hat\sigma^l_a  \hat\sigma_0^+ \hat\sigma^-_{l,1}}$, while precisely canceling the Zeeman term $\smash{\hat\sigma^z_0 + \hat\sigma^z_{l,1}}$ in $\hat H_{\rm field}$. Thus, up to $O(g^3/\Delta^2)$ corrections, $\smash{\hat H_{\rm eff}}$ equals the desired Hamiltonian in Eq.~\eqref{eq:HF_3leg} with $J_0 = 2g^2/\Delta$.

Our protocol repeatedly excites the central spin before letting the drive propagate that excitation outward. The coupling $J_0$ sets the time $\tau$ to transfer an excitation from the central spin to the first ring, $\tau = \pi/(2\sqrt{3}J_0)$. Thus, we start with a single excitation on the central spin and reset it to $\uparrow$ after each time interval $\tau$, corresponding to a large number of drive periods, $n = \lfloor \tau \Delta / (2\pi) \rfloor$. The reset step can be realized as measurement plus feedback: If the central spin is found to be $\downarrow$, we flip it using a $\pi$ pulse, stopping the evolution after $R$ pulses to ensure that only the symmetric fermion modes are populated. 

\begin{figure}[ht]
\includegraphics[width=\columnwidth]{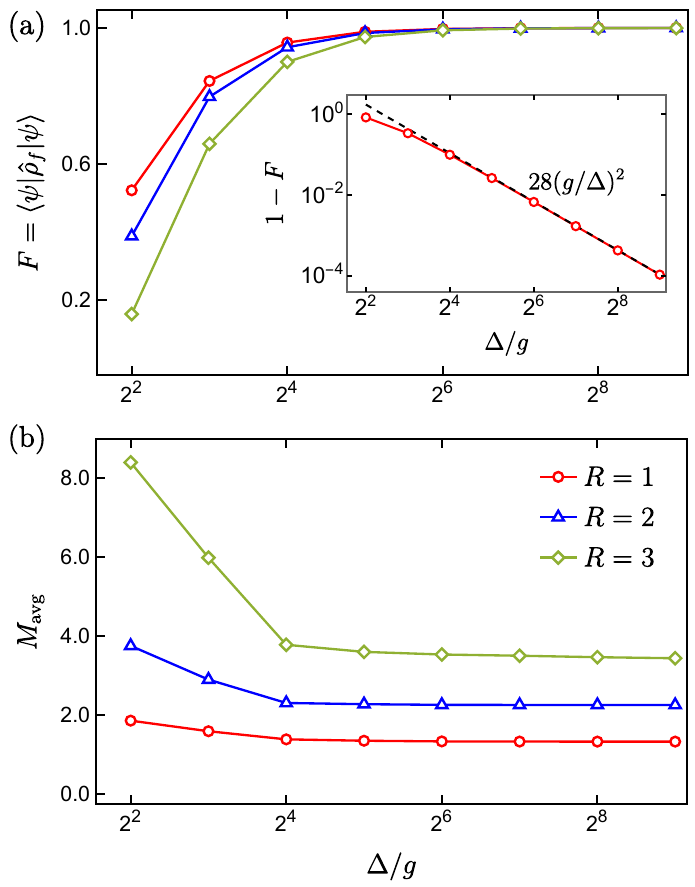}
\caption{(a) Many-body fidelity of the $3$-leg steady state $\hat\rho_f$ generated by the drive plus reset protocol with $J = 2\sqrt{3} g^2/\Delta$ as a function of the rescaled drive frequency $\Delta/g$, approaching $1$ for $\Delta/g \gg 1$. (b) Average number of reset steps required to reach the steady state, $M_{\rm avg}$, saturates with increasing $\Delta/g$.
}
\label{fig:floquet}
\end{figure}

The protocol generates a trajectory conditioned on the measurement outcomes. The evolution over $n$ drive cycles is generated by the unitary $\smash{\hat U^n}$, where $\smash{\hat U}$ is the one-cycle propagator. The reset step either acts the projector $\smash{\hat P_0^{\uparrow} = (1+\hat\sigma^z_0)/2}$ or flips the spin with $\hat\sigma^+_0$. In terms of the combined Kraus maps, $\smash{\hat K_{\uparrow} = \hat P_0^{\uparrow} \hat U^n}$ and $\smash{\hat K_{\downarrow} = \hat\sigma^+_0 \hat U^n}$, the final unnormalized state can be written as
\begin{equation}
    \ket{\psi (\{ m_j \})} = \hat K_{\downarrow} (\hat K_{\uparrow})^{m_R} \cdots \hat K_{\downarrow} (\hat K_{\uparrow})^{m_1} \ket{\psi_i} \, ,
    \label{eq:psi_traj}
\end{equation}
where $\ket{\psi_i}$ is the initial state and $m_j$'s denote the numbers of consecutive spin-$\uparrow$ measurements. The ensemble-averaged density matrix is given by
\begin{equation}
    \hat\rho_f = \sum_{\{m_j\}} \ket{\psi(\{ m_j \})} \bra{\psi(\{ m_j \})} = \left[ \mathcal{M}_{\downarrow} (1 - \mathcal{M}_{\uparrow})^{-1} \right]^R \! \hat\rho_i \, ,
\end{equation}
where $\hat\rho_i \coloneqq \ket{\psi_i} \bra{\psi_i}$ and $\mathcal{M}_s \hat\rho \coloneqq \hat K_s \hat\rho \hat K_s^{\dagger}$. Figure \ref{fig:floquet}(a) shows the resulting fidelity for uniform hopping between the symmetric fermion modes, $J = \sqrt{3} J_0$ [see Eq.~\eqref{eq:fermion_modes}]. The fidelity, given by the many-body overlap with the desired MPS in Eq.~\eqref{eq:3leg_finalstate}, approaches unity for $\Delta \gg g$, with the error falling off as $(g/\Delta)^2$ regardless of the number of rings. Hence, every trajectory deterministically reaches the desired entangled steady state for $\Delta \gg g$.

The preparation time can also be estimated using the maps. From Eq.~\eqref{eq:psi_traj}, the average number of reset steps is given by
\begin{equation}
    M_{\rm avg} = \sum_{\{m_j\}} \langle \psi (\{ m_j \}) \ket{\psi (\{ m_j \})} \sum_{j=1}^R (m_j+1) \, .
\end{equation}
Substituting $\langle \psi \ket{\psi} = {\rm Tr} \big( \mathcal{M}_{\downarrow} \mathcal{M}_{\uparrow}^{m_r} \cdots \mathcal{M}_{\downarrow} \mathcal{M}_{\uparrow}^{m_1} \hat\rho_i \big)$ gives
\begin{equation}
    M_{\rm avg} = \sum_{j=1}^R {\rm Tr} \left[ \mathcal{S}^{R-j+1} (1-\mathcal{M}_{\uparrow})^{-1} \mathcal{S}^{j-1} \hat\rho_i \right] ,
\end{equation}
where $\mathcal{S} \coloneqq \mathcal{M}_{\downarrow} (1-\mathcal{M}_{\uparrow})^{-1}$. Figure \ref{fig:floquet}(b) shows that $M_{\rm avg}$ saturates with increasing $\Delta/g$ for $J \sim g^2/\Delta$. This is expected because, to leading order, the unitary $\smash{\hat U^n}$ and the maps are independent of $g/\Delta$. Hence, the average preparation time scales as $\tau \sim \Delta / g^2$ and the higher-order corrections in $\smash{\hat H_{\rm eff}}$ do not come into play. 

Using the equivalence to the free-fermion Hamiltonian in Eq.~\eqref{eq:fermion_hamil}, we find that the preparation time grows as $R^3$ for $R \gg 1$ (see Appendix \hyperref[app:Floquet]{E}). However, for system sizes relevant to current experiments (few rings), it takes only a few hopping times to reach the steady state [Fig.~\ref{fig:floquet}(b)]. Similar results for fidelity and preparation time are found for two legs. %(Appendix \hyperref[app:Floquet]{E}).

\section{Conclusions}

We have shown how simulating local fermions on a star-shaped network of qubits allows one to controllably generate long-range multipartite entanglement. By combining static, nearest-neighbor exchange interactions with a single dissipative drive acting on the central qubit, our approach stabilizes a rich variety of highly entangled many-body states. The underlying mechanism can be easily understood as the selective filling of rotationally symmetric fermion modes. The mapping of the fermion dynamics onto qubits requires only a few ancilla qubits that mediate the central coupling, whose number is independent of the chain length $R$. Furthermore, the presence of noncommuting strong symmetries enables quantum information initially stored in the ancilla to be nonlocally encoded in a decoherence-free subspace.

A key feature of this approach is the diversity of structured entangled steady states accessible within the same architecture. By varying the number of legs and the initial state of the ancilla qubits, one can access $W$ states of distant qubits, rainbow states of Bell pairs, and an important family of SO($N$)-symmetric MPS with tunable bond dimension, nonlocal string correlations, and SPT order. The latter, exemplified by the AKLT state in the three-leg geometry, establishes a connection between local dissipative driving in qubit networks and topological phases of quantum matter.

From the perspective of quantum state preparation, our approach offers several attractive features. Entanglement is generated autonomously throughout the network without the need for spatially distributed dissipative drives, postselection, or the implementation of a prescribed sequence of quantum gates along the legs. Moreover, rather than engineering different dissipative processes for different target states, the protocol exploits fermionic statistics as a common mechanism for generating distinct forms of multipartite entanglement.

We have also shown how the required ancilla-mediated interactions can be engineered by periodic driving, with the desired effective Hamiltonian emerging in the high-frequency regime. Combined with local resetting of the central qubit to populate the symmetric fermion modes, this provides a possible route toward experimental implementation on existing quantum simulator platforms within accessible timescales.

A subtlety of the protocol is that excitations of the rotationally non-symmetric fermion modes are preserved by the ideal dynamics. While we have discussed the evolution of fermion vacuum states, for which these modes remain empty, other initial states can lead to a wider set of steady states. However, such modes can also be excited by anisotropic perturbations, which can eventually populate all the fermion modes at very long times, destroying the entanglement. Engineering selective loss channels for the non-symmetric modes on the first ring, drawing on techniques for symmetry-selective reservoir engineering \cite{KimchiSchwartz2016, Chen2025} or reset-based dissipative cooling \cite{Mi2024, Kishony2025}, could extend the protocol to more general initial states and improve its robustness. 

More broadly, our findings suggest that the simulation of simple fermionic models in suitable qubit networks can provide a versatile route to the dissipative generation and stabilization of structured multipartite entanglement.

\section*{Acknowledgments}
We thank Ajit Balram, Mukul Laad, and Dan Stamper-Kurn for stimulating discussions. RBS and SD acknowledge support by the Anusandhan National Research Foundation (ANRF), India under the Prime Minister Early Career Research Grant (Project No. ANRF/ECRG/2024/005069/PMS).

\section*{Appendix A: Sensitivity of the rainbow-cat state}
\phantomsection\label{app:rainbow_cat}

The two rainbow states $\ket{R_{\pm}}$ in Eqs.~\eqref{eq:R+} and \eqref{eq:R-} are eigenstates of the antisymmetric exchange between mirror-conjugate sites,
\begin{equation}
    \hat{V}_j = {\rm i} \big(\hat{\sigma}_{1,j}^-\hat{\sigma}_{2,j}^+ - \hat{\sigma}_{1,j}^+\hat{\sigma}_{2,j}^- \big) \,,
\end{equation}
with $\hat{V}_j \ket{R_{\pm}} = \pm (-1)^{R-j} \ket{R_{\pm}}$. Hence, they acquire a macroscopic relative phase under the staggered antisymmetric exchange
\begin{equation}
    \hat{V} = \sum_{j=1}^R (-1)^{R-j} \epsilon_j \hat{V}_j \, ,
    \label{eq:sensing_field}
\end{equation}
which gives $\hat{V} \ket{R_{\pm}} = \pm R \, \bar{\epsilon} \ket{R_{\pm}}$, where $\bar{\epsilon} \coloneqq \frac1R \sum_{j=1}^R \epsilon_j$. Thus, one can sense $\smash{\hat{V}}$ to a Heisenberg-limited precision of $O(1/R)$ by preparing an equal superposition of $\ket{R_{\pm}}$.

However, the presence of such a field can also affect the state preparation. To model this, we consider the same protocol with the Hamiltonian $\hat{H} = \hat{H}_F + \hat{V}$, where $\hat{H}_F$ is given in Eq.~\eqref{eq:HF_2leg}. Using the map in Eqs.~\eqref{eq:2leg_c0}--\eqref{eq:2leg_c2j}, we write $\smash{\hat{V}_j}$ in terms of the fermion modes,
\begin{equation}
    \hat{V}_j = \hat{\sigma}^z_a \,
    (-1)^{\sum_{k=1}^{j-1} \hat{\alpha}_k^{\dagger} \hat{\alpha}_k + \hat{\beta}_{1,k}^{\dagger} \hat{\beta}_{1,k}}
    \big( \hat{\beta}_{1,j}^{\dagger} \hat{\beta}_{1,j} - \hat{\alpha}_j^{\dagger} \hat{\alpha}_j \big) \, .
\end{equation}
From the map, $\hat{\sigma}^z_a$ anticommutes with the fermion modes on both legs. Thus, $\smash{\hat{V}_j}$ cannot excite any fermion. Setting the antisymmetric mode populations to zero, we find
\begin{equation}
    \hat{V} = -\sum_{j=1}^R (-1)^{R-j} \epsilon_j \, \hat{\sigma}^z_a \left[ (-1)^{\sum_{k=1}^{j-1} \hat{\alpha}_k^{\dagger} \hat{\alpha}_k} \right] \hat{\alpha}_j^{\dagger} \hat{\alpha}_j \, ,
\end{equation}
whereas the original Hamiltonian is
\begin{equation}
    \hat{H}_F = -\sqrt{2} J_0 \alpha_0^{\dagger} \hat{\alpha}_1 - J \sum_{j=1}^{R-1} \hat{\alpha}_j^{\dagger} \hat{\alpha}_{j+1} + \text{h.c.} \, ,
\end{equation}
and the Lindblad operator is $\hat{L} = \sqrt{\gamma} \hat{\alpha}_0^{\dagger}$. This is equivalent to an interacting fermion chain coupled to an Ising spin $\hat{\sigma}^z_a \in \{\pm 1\}$. The corresponding Fock states are
\begin{equation}
    \ket{\{n_j\}}_{\pm} = (\hat\alpha_0^\dagger)^{n_0} (\hat\alpha_1^\dagger)^{n_1} \cdots (\hat\alpha_R^\dagger)^{n_R} \ket{0}_{\pm} \, ,
\end{equation}
where the two vacua satisfy $\hat{\sigma}^z_a \ket{0}_{\pm} = \pm \ket{0}_{\pm}$. These correspond to the ancilla being either $\uparrow$ or $\downarrow$ and all the other spins pointing $\downarrow$. As $\smash{\hat{H}}$ conserves the total fermion number and $\smash{\hat{L}}$ injects fermions, eventually all the $\alpha$ modes get populated and the system reaches the subspace spanned by the two rainbow states, $\ket{R}_{\pm} = \ket{1,1,\dots, 1}_{\pm}$.

The dynamics has a strong parity symmetry
\begin{equation}
    \hat{Q} = \hat{\sigma}^z_a \, (-1)^{\sum_{j=1}^R \hat{\alpha}_j^{\dagger} \hat{\alpha}_j} \, ,
\end{equation}
which commutes with both $\hat{H}$ and $\hat{L}$. Consequently, the two parity sectors evolve separately with conserved populations. Since $\hat{Q} \ket{0}_{\pm} = \pm \ket{0}_{\pm}$ and $\hat{Q} \ket{R}_{\pm} = \pm \ket{R}_{\pm}$, an equal superposition of $\ket{0}_{\pm}$ evolves to a steady state with equal populations in the two rainbow states. 

\begin{figure}[ht]
\includegraphics[width=\columnwidth]{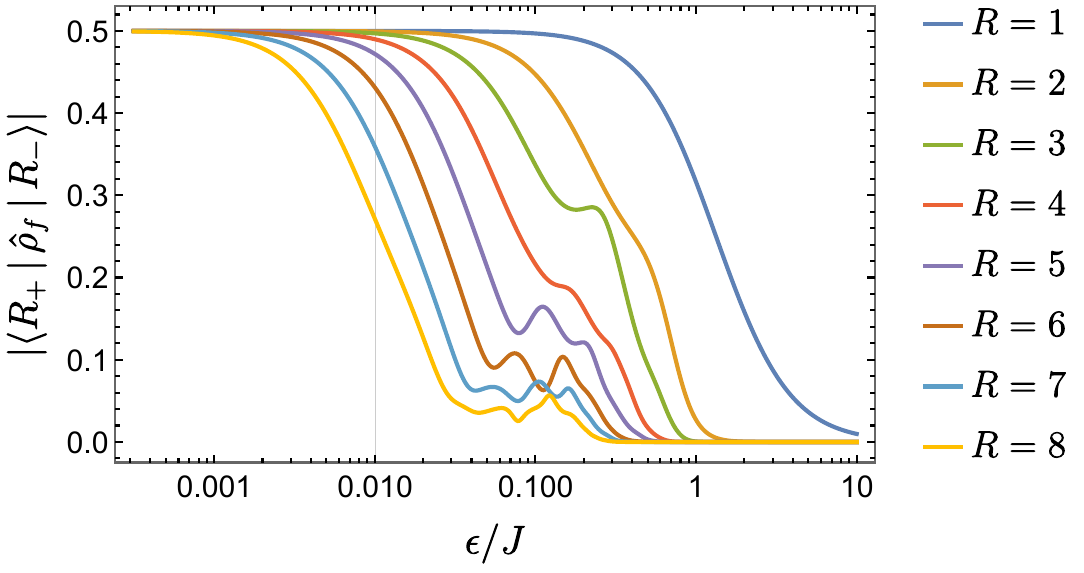}
\caption{Steady-state coherence between the rainbow states after starting from $\smash{(\ket{\uparrow}_a+\ket{\downarrow}_a) \ket{\uparrow}_0 \ket{\downarrow \cdots \downarrow}}$ in the presence of the field in Eq.~\eqref{eq:sensing_field} with $\epsilon_j = \epsilon$ for $J_0/J=1$ and $\gamma/J=2$.}
\label{fig:rainbow_cat}
\end{figure}

However, the steady state is not necessarily a pure cat state. The perturbation $\smash{\hat{V}}$ reduces the coherence between $\smash{\ket{R}_{\pm}}$, as shown in Fig.~\ref{fig:rainbow_cat} for $\epsilon_j = \epsilon$. The coherence falls quadratically with $\epsilon$ and decreases slowly with $R$. Nonetheless, single experimental runs can reach a pure cat state, as we discuss below.

The Lindblad dynamics can be thought of as averaging over stochastic pure-state trajectories that undergo the fermion injections at random times. Indeed, such a trajectory corresponds to an experimental run where the injection events are continuously monitored. In between two such events, the system evolves under the effective non-Hermitian Hamiltonian $\hat{K} = \hat{H} - ({\rm i}/2) \hat{L}^{\dagger} \hat{L}$, which is block diagonal in the two parity sectors. Crucially, these two blocks can be shown to be related as $K_- = -S K_+^* S$, where $S$ is the number parity of the odd rings. The injection events, $\smash{\hat{\alpha}_0^{\dagger}}$, also act identically in the two blocks and commute with $S$. Due to this symmetric evolution, an equal superposition of $\ket{0}_{\pm}$ evolves to an equal superposition of $\ket{R}_{\pm}$ for every trajectory. Thus, every trajectory reaches a rainbow-cat state, albeit with a random phase difference between $\ket{R}_{\pm}$ that depends on the timing of the injection events. In the averaged density matrix, the coherence is reduced because of this randomness.

\section*{Appendix B: Exact properties of the AKLT steady state}
\phantomsection\label{app:AKLT}

The properties of the AKLT steady state in Eq.~\eqref{eq:AKLT_mps} can be calculated by successively tracing out the rings, starting from the outermost one. Each ring connects two virtual spin-$1/2$ degrees of freedom, represented by the ancilla Pauli matrices. Tracing out a ring transforms the density matrix on one virtual bond into that on the next through the transfer channel
\begin{equation}
    \mathcal E(\hat X)\equiv\frac13\sum_{l=1}^3\hat\sigma_a^l\hat X\hat\sigma_a^l.
    \label{eq:AKLT_transfer}
\end{equation}
Thus, starting from the initial ancilla density matrix $\hat\rho_a$, the virtual density matrix across the bond between rings $j$ and $j+1$ is $\mathcal E^{R-j}(\hat\rho_a)$. This simple construction allows us to calculate the entanglement spectrum, spin correlations, and local magnetization.

Using Pauli algebra, $\mathcal E(\hat 1)=\hat 1$ and $\mathcal E(\hat\sigma_a^\mu)=-\hat\sigma_a^\mu/3$ for $\mu=x,y,z$. Thus, each successive ring reduces the polarization of the virtual spin-$1/2$ by a factor $-1/3$. Writing the initial ancilla density matrix as $\smash{\hat\rho_a=(\hat 1+\mathbf r\cdot\hat{\boldsymbol\sigma}_a)/2}$, where $\mathbf r$ is the Bloch vector, we obtain
\begin{equation}
    \mathcal E^m(\hat\rho_a)=\frac12\left[\hat 1+\left(\!-\frac13\right)^{\!m}\mathbf r\cdot\hat{\boldsymbol\sigma}_a\right].
    \label{eq:AKLT_transfer_power}
\end{equation}

We first calculate the entanglement spectrum for a bipartition with the ancilla and rings $1,\ldots,j$ on one side and the outer $R-j$ rings on the other. For each ancilla basis state $\ket{s}_a$, with $s=\uparrow,\downarrow$, define
\begin{equation}
    \ket{\chi_s^{(j)}}=\frac1{3^{j/2}}\sum_{l_1,\ldots,l_j}\left(\hat\sigma_a^{l_1}\cdots\hat\sigma_a^{l_j}\ket{s}_a\right)\otimes\ket{l_1,\ldots,l_j}.
\end{equation}
These are orthonormal states of the ancilla and the first $j$ rings. Tracing out the remaining $R-j$ rings, the reduced density matrix of this subsystem becomes
\begin{equation}
    \hat\rho_{\leq j}=\sum_{s,s'}\left[\mathcal E^{R-j}(\hat\rho_a)\right]_{ss'}\ket{\chi_s^{(j)}}\bra{\chi_{s'}^{(j)}}.
\end{equation}
As the states $\ket{\chi_s^{(j)}}$ are orthonormal, the nonzero eigenvalues of $\hat\rho_{\leq j}$ are precisely those of $\mathcal E^{R-j}(\hat\rho_a)$, given by Eq.~\eqref{eq:AKLT_transfer_power}. For a pure ancilla state, $|\mathbf r|=1$, these are
\begin{equation}
    \lambda_\pm=\frac12\left(1\pm3^{j-R}\right).
    \label{eq:AKLT_spectrum_appendix}
\end{equation}
Thus the entanglement spectrum becomes twofold degenerate exponentially with distance from the outer boundary, with correlation length $\xi=1/\ln3$.

To calculate the spin correlations, we note that inserting a spin operator on a ring modifies the sum over its leg index. For example, using $\hat S^z={\rm i}(\ket{2}\bra{1}-\ket{1}\bra{2})$, the corresponding operation on a virtual operator $\smash{\hat X}$ is
\begin{equation}
    \mathcal E_z(\hat X)=\frac{\rm i}{3}\left(\hat\sigma_a^x\hat X\hat\sigma_a^y-\hat\sigma_a^y\hat X\hat\sigma_a^x\right).
\end{equation}
Pauli algebra gives $\mathcal E_z(\hat 1)=-2\hat\sigma_a^z/3$ and $\mathcal E_z(\hat\sigma_a^z)=(2/3)\hat 1$, while $\mathcal E_z(\hat\sigma_a^{x,y})=0$. For two rings $i<j$, we first trace out the rings beyond $j$ and insert $\smash{\hat S_j^z}$, obtaining $-\hat\sigma_a^z/3+\smash{(-1/3)^{R-j}r_z\hat 1/3}$. Tracing out each of the $j-i-1$ intermediate rings multiplies the first term by $-1/3$, while leaving the second unchanged. Finally, inserting $\hat S_i^z$ and taking the trace converts the first term into the identity, whereas the second becomes traceless and does not contribute. The same calculation applies to the other spin components, yielding
\begin{equation}
    \langle\hat S_i^\mu\hat S_j^\mu\rangle=\frac43\left(-\frac13\right)^{j-i},
    \qquad \mu=x,y,z.
    \label{eq:AKLT_corr_appendix}
\end{equation}
Thus, ordinary spin correlations decay exponentially, regardless of the initial ancilla state.

The string correlations follow in the same way, except that each intermediate ring contains a $\pi$ rotation instead of the identity. Using $\smash{e^{{\rm i}\pi\hat S^z}}=-\ket{1}\bra{1}-\ket{2}\bra{2}+\ket{3}\bra{3}$, the transfer channel for these rings becomes
\begin{equation}
    \mathcal F_z(\hat X)=\frac13\left(-\hat\sigma_a^x\hat X\hat\sigma_a^x-\hat\sigma_a^y\hat X\hat\sigma_a^y+\hat\sigma_a^z\hat X\hat\sigma_a^z\right).
\end{equation}
Crucially, $\mathcal F_z(\hat\sigma_a^z)=\hat\sigma_a^z$, whereas the ordinary transfer channel for tracing out gives $\mathcal E(\hat\sigma_a^z)=-\hat\sigma_a^z/3$. Thus the virtual polarization created by the first spin insertion survives unchanged through the intermediate rings. Repeating the preceding calculation gives
\begin{equation}
    -\left\langle\hat S_i^\mu\prod_{k=i+1}^{j-1}e^{i\pi\hat S_k^\mu}\hat S_j^\mu\right\rangle=\frac49,
    \qquad \mu=x,y,z.
    \label{eq:AKLT_string_appendix}
\end{equation}
The string order therefore arises because the intermediate rotations preserve the virtual spin polarization that would otherwise decay. As in the ordinary correlations, the terms depending on the initial ancilla state $\ket{\phi}_a$ vanish upon taking the final trace. Both results hold exactly for arbitrary $R$ and $\ket{\phi}_a$.

Finally, the reduced density matrix of ring $j$ is obtained by tracing out all other rings and the ancilla. Its matrix elements are thus
\begin{equation}
    (\hat\rho_j)_{ll'}=\frac13\operatorname{Tr}\left[\hat\sigma_a^l\mathcal E^{R-j}(\hat\rho_a)\hat\sigma_a^{l'}\right].
\end{equation}
Substituting Eq.~\eqref{eq:AKLT_transfer_power}, we find that all the diagonal elements of $\hat\rho_j$ equal $1/3$, corresponding to equal excitation probabilities on the three legs. The offdiagonal elements depend on the initial ancilla polarization. For example, using $\hat\sigma_a^y\hat\sigma_a^x=-i\hat\sigma_a^z$, we obtain
\begin{equation}
    (\hat\rho_j)_{12}=-\frac{{\rm i}}{3}\left(-\frac13\right)^{R-j}r_z.
\end{equation}
Other elements follow by cyclic permutations of $x,y,z$. Comparing with the spin-$1$ generators in Eqs.~\eqref{eq:AKLT_Sx}--\eqref{eq:AKLT_Sz}, we can write the full reduced density matrix as
\begin{equation}
    \hat\rho_j=\frac13\left[\hat 1+\left(-\frac13\right)^{R-j}\mathbf r\cdot\hat{\mathbf S}_j\right].
    \label{eq:AKLT_rho_appendix}
\end{equation}
Since $\operatorname{Tr}(\hat S^\mu\hat S^\nu)=2\delta_{\mu\nu}$, the local magnetization is
\begin{equation}
    \langle\hat{\mathbf S}_j\rangle=\frac23\left(-\frac13\right)^{R-j}\mathbf r.
    \label{eq:AKLT_magnetization_appendix}
\end{equation}
This gives the staggered magnetization exponentially localized near the outer boundary. Summing over all rings yields $\sum_j\langle\hat{\mathbf S}_j\rangle=[1-(-1/3)^R]\mathbf r/2$. Meanwhile, tracing out all $R$ rings gives the final ancilla polarization $\langle\hat{\boldsymbol\sigma}_a\rangle=(-1/3)^R\mathbf r$. Together, these give $\langle\hat{\boldsymbol\sigma}_a/2+\sum_j\hat{\mathbf S}_j\rangle=\mathbf r/2$, showing how the initial spin-$1/2$ polarization is distributed over the AKLT chain.

\section*{Appendix C: String order in the SO($N$)-symmetric MPS}
\phantomsection\label{app:SON}

The spin correlations and the string order of the $N$-leg steady state in Eq.~\eqref{eq:SON_mps} can be calculated following the same approach as in Appendix~\hyperref[app:AKLT]{B}. Tracing out one ring transforms an operator on the virtual bond as
\begin{equation}
    \mathcal E(\hat X)=\frac1N\sum_{l=1}^N\hat\Gamma^l\hat X\hat\Gamma^l.
    \label{eq:SON_transfer}
\end{equation}
Consider the virtual rotation generator $\hat J^{pq}=-i\hat\Gamma^p\hat\Gamma^q/2$ with $p \neq q$, which anticommutes with $\smash{\hat\Gamma^p}$ and $\smash{\hat\Gamma^q}$, but commutes with all the other generators. Thus, two terms in Eq.~\eqref{eq:SON_transfer} change its sign, while the remaining $N-2$ terms leave it unchanged, giving
\begin{equation}
    \mathcal E(\hat J^{pq})=\left(1-4/N\right)\hat J^{pq}.
    \label{eq:SON_transfer_J}
\end{equation}
Therefore, this virtual spin component is damped by the factor $1-4/N$ upon tracing out each ring.

To relate this to physical spin correlations, recall that $\hat L^{p,q}={\rm i}(\ket{q}\bra{p}-\ket{p}\bra{q})$ exchanges excitations between legs $p$ and $q$. Since these two excitation states are accompanied by $\hat\Gamma^p$ and $\hat\Gamma^q$ in the MPS, inserting $\hat L^{p,q}$ on a ring modifies the transfer channel to
\begin{equation}
    \mathcal E_{pq}(\hat X)=\frac{\rm i}{N}\left(\hat\Gamma^p\hat X\hat\Gamma^q-\hat\Gamma^q\hat X\hat\Gamma^p\right).
    \label{eq:SON_spin_transfer}
\end{equation}
In particular, $\mathcal E_{pq}(\hat 1)=-4\hat J^{pq}/N$, directly connecting the physical spin operator to the corresponding virtual rotation generator. More generally, using the Clifford algebra and cyclicity of the trace gives
\begin{align}
    \operatorname{Tr}[\mathcal E_{pq}(\hat X)]&=\frac4N\operatorname{Tr}[\hat J^{pq}\hat X], 
    \label{eq:SON_spin_identity1}\\
    \operatorname{Tr}[\hat J^{pq}\mathcal E_{pq}(\hat X)]&=-\frac1N\operatorname{Tr}(\hat X).
    \label{eq:SON_spin_identity2}
\end{align}

To calculate the correlation between two rings $i<j$, we first trace out the rings beyond $j$, obtaining the virtual density matrix $\hat\rho_j=\mathcal E^{R-j}(\hat\rho_A)$, where $\hat\rho_A$ is the initial ancilla state. Inserting $\smash{\hat L_j^{p,q}}$ then gives $\smash{\operatorname{Tr}[\hat J^{pq}\mathcal L_{pq}(\hat\rho_j)]}=-1/N$ from Eq.~\eqref{eq:SON_spin_identity2}. As we trace out each of the $j-i-1$ intermediate rings, this quantity is multiplied by $1-4/N$, according to Eq.~\eqref{eq:SON_transfer_J}. Finally, inserting $\smash{\hat L_i^{p,q}}$ and using Eq.~\eqref{eq:SON_spin_identity1}, we obtain
\begin{equation}
    \langle\hat L_i^{p,q}\hat L_j^{p,q}\rangle=-\frac4{N^2}\left(1-\frac4N\right)^{j-i-1}.
    \label{eq:SON_corr_appendix}
\end{equation}
Thus, the ordinary spin correlations decay exponentially with separation, with the decay constant $1-4/N$.

For the string correlation, we insert the $\pi$ rotations $\smash{e^{{\rm i}\pi\hat L^{p,q}}}$ on the intermediate rings. As per Eq.~\eqref{eq:SON_parity}, these rotations change the signs of the states $\ket{p}$ and $\ket{q}$, leaving the other excitation states unchanged. The transfer channel on each intermediate ring therefore becomes
\begin{equation}
    \mathcal F_{pq}(\hat X)= \mathcal E(\hat X) - \frac2N \left( \hat\Gamma^p\hat X\hat\Gamma^p +\hat\Gamma^q\hat X\hat\Gamma^q \right) .
    \label{eq:SON_string_transfer}
\end{equation}
Unlike $\mathcal E$, this channel satisfies $\mathcal E_{pq}(\hat J^{pq})=\hat J^{pq}$. Consequently, the quantity $\smash{\operatorname{Tr}[\hat J^{pq}\hat X]}$ is preserved, rather than damped through intermediate rings. The spin insertions at rings $i$ and $j$ contribute the same factors as before, yielding
\begin{equation}
    -\left\langle\hat L_i^{p,q}\prod_{k=i+1}^{j-1}e^{i\pi\hat L_k^{p,q}}\hat L_j^{p,q}\right\rangle=\frac4{N^2}.
    \label{eq:SON_string_appendix}
\end{equation}
Thus, the string order remains constant with separation because the intermediate $\pi$ rotations prevent the decay of the corresponding virtual spin component. Both correlation functions are independent of the initial ancilla state and hold exactly for arbitrary $R$, for both odd and even $N$. This explains why the generalized string order persists despite the different entanglement structures of the odd- and even-leg steady states.

\section*{Appendix D: Encoding of quantum information by strong symmetries}
\phantomsection\label{app:sym}

Here we show how the strong symmetries in Eq.~\eqref{eq:strong_sym_Ul} preserve the quantum information initially stored in the ancillas. From in MPS Eq.~\eqref{eq:SON_mps}, the map from the initial ancilla state $\ket{\phi}_A$ to the steady state $\ket{\Psi}$ is given by
\begin{equation}
    \hat M_R=\frac{1}{N^{R/2}}\sum_{l_1,\ldots,l_R=1}^N
    \hat\Gamma^{l_1}\cdots\hat\Gamma^{l_R}\otimes
    \ket{l_1,\ldots,l_R}.
\end{equation}
Since the states $\ket{l_1,\ldots,l_R}$ are orthonormal, only terms with identical leg configurations contribute to $\smash{\hat M_R^\dagger\hat M_R}$. Furthermore, each $\hat\Gamma^l$ is Hermitian and squares to the identity, which gives
\begin{equation}
    \hat M_R^\dagger\hat M_R
    =\frac{1}{N^R}\sum_{l_1,\ldots,l_R=1}^N
    (\hat\Gamma^{l_1}\cdots\hat\Gamma^{l_R})^\dagger
    (\hat\Gamma^{l_1}\cdots\hat\Gamma^{l_R})
    =\hat 1.
    \label{eq:MR_isometry}
\end{equation}
Thus, the mapping preserves the inner product between any two initial ancilla states, $\langle\Psi_{\phi'}|\Psi_\phi\rangle=\langle\phi'|\phi\rangle$.

We next consider the action of the strong symmetry $\hat U_l=\hat\Gamma^l\prod_{k\ne l}\hat P_k$ on the steady state. For a configuration $\smash{\ket{l_1,\ldots,l_R}}$, let $n_l$ denote the number of rings whose excitation lies on leg $l$. Since each ring contains exactly one excitation, there are $R-n_l$ excitations on the other legs. The corresponding parity operators therefore give
\begin{equation}
    \prod_{k\ne l}\hat P_k\ket{l_1,\ldots,l_R}
    =(-1)^{R-n_l}\ket{l_1,\ldots,l_R}.
\end{equation}
On the other hand, the Clifford algebra implies that $\hat\Gamma^l$ anticommutes with $\hat\Gamma^{l_j}$ whenever $l_j\ne l$, while commuting with it when $l_j=l$. Thus, moving $\smash{\hat\Gamma^l}$ through the product of Clifford generators produces exactly the same sign,
\begin{equation}
    \hat\Gamma^l\hat\Gamma^{l_1}\cdots\hat\Gamma^{l_R}
    =(-1)^{R-n_l}\hat\Gamma^{l_1}\cdots\hat\Gamma^{l_R}\hat\Gamma^l.
\end{equation}
The signs from the leg parities and the Clifford anticommutation thus cancel. Applying $\hat U_l$ to each term of the steady state therefore gives
\begin{equation}
    \hat U_l\hat M_R=\hat M_R\hat\Gamma^l.
    \label{eq:MR_symmetry}
\end{equation}
Hence, each strong symmetry $\hat U_l$ acts within the steady-state manifold exactly as the corresponding Clifford generator $\hat \Gamma^l$ acts on the initial ancilla state. Together with Eq.~\eqref{eq:MR_isometry}, this establishes that the $2^{\lfloor N/2\rfloor}$ orthogonal ancilla states are mapped onto an equally large subspace of orthogonal steady states, with their quantum coherences preserved.

\phantomsection
\section*{Appendix E: Scaling of the preparation time}
\label{app:Floquet}

Here, we derive the asymptotic scaling of the preparation time in the protocol based on periodic resetting of the central qubit. Since only the rotationally symmetric fermion modes are populated, the dynamics reduces to that of a single free-fermion chain,
\begin{equation}
    \hat H_{\rm s}
    =-t_0\hat\alpha_0^\dagger\hat\alpha_1
    -t\sum_{j=1}^{R-1}\hat\alpha_j^\dagger\hat\alpha_{j+1}
    +\mathrm{h.c.},
\end{equation}
with periodic resetting of the central site to the occupied state at intervals of $\tau=\pi/(2t_0)$. Here, $t_0$ denotes the effective hopping amplitude between the central site and the symmetric mode of the first ring.

It is useful to describe the dynamics in terms of holes, for which the resetting corresponds to loss at site $0$. Let $h$ denote the single-particle Hamiltonian corresponding to $\hat H_{\rm s}$, and define the projected propagator
\begin{equation}
    B=P e^{-ih\tau}P,\qquad P=\hat 1-|0\rangle\langle 0|,
\end{equation}
where $B$ is restricted to sites $1,\ldots,R$. The hole correlation matrix after $n$ hopping and resetting cycles is
\begin{equation}
    C(n)=B^n(B^\dagger)^n.
\end{equation}
Since the fermionic state remains Gaussian, the probability of complete filling is
\begin{equation}
    p_{\rm F}(n)=\det[\hat 1_R-C(n)],
\end{equation}
which yields the mean number of reset cycles
\begin{equation}
    M_{\rm avg}=\sum_{n=0}^{\infty}[1-p_{\rm F}(n)].
\end{equation}

The scaling of $M_{\rm avg}$ with $R$ can be understood from the standing-wave eigenstates of the chain comprising sites $1,\ldots,R$,
\begin{equation}
    \varphi_m(j)=\sqrt{\frac{2}{R+1}}\sin(k_m j),\qquad k_m=\frac{m\pi}{R+1}.
\end{equation}
As the removal of a hole requires hopping from site $1$ to site $0$, the loss probability is governed by the weight of the corresponding mode at site $1$. For the long-wavelength modes ($m\ll R$),
\begin{equation}
    |\varphi_m(1)|^2=\frac{2}{R+1}\sin^2 k_m
    \simeq\frac{2\pi^2m^2}{R^3}.
\end{equation}
Consequently, one expects the decay rates of these modes to scale as $m^2/R^3$. Indeed, diagonalizing the projected propagator $B$, we find that the eigenvalues $z_m$ closest to the unit circle satisfy
\begin{equation}
    -\ln|z_m|^2\simeq\frac{cm^2}{R^3},
\end{equation}
where $c$ is a positive dimensionless constant. Analogous slowly decaying modes occur near the opposite edge of the single-particle band.

The slowest modes thus decay over $\sim R^3$ reset cycles. Since the lifetimes of the other long-lived modes scale as $R^3/m^2$ and $\sum_m m^{-2}$ converges, the mean preparation time also scales as $M_{\rm avg}\sim R^3$. This scaling is confirmed by evaluating the expression for $M_{\rm avg}$ numerically. Physically, the cubic scaling results from the weak coupling of long-wavelength modes to the reset site, despite the underlying ballistic transport of fermions along the chain.

\end{document}